\documentclass{IEEEoj}
\usepackage{fix-cm}
\usepackage{cite}
\usepackage{amsmath,amssymb,amsfonts}
\usepackage[dvipsnames]{xcolor} 
\usepackage{graphicx}
\usepackage{textcomp,balance}
\def\BibTeX{{\rm B\kern-.05em{\sc i\kern-.025em b}\kern-.08em
    T\kern-.1667em\lower.7ex\hbox{E}\kern-.125emX}}
\AtBeginDocument{\definecolor{ojcolor}{cmyk}{0.93,0.59,0.15,0.02}}
\def\OJlogo{\vspace{-4pt}\hskip-4pt\includegraphics[height=18pt]{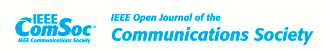}}

\usepackage[utf8]{inputenc}
\usepackage{bm}
\usepackage{amsthm}
\usepackage{algorithm}
\usepackage{algpseudocode} 
\usepackage{siunitx}
\usepackage{soul}
\usepackage{comment}
\usepackage{cuted}
\usepackage{stfloats}
\usepackage{refcount}
\usepackage{multirow}
\usepackage{array}
\usepackage{booktabs}
\usepackage{tabularx}
\usepackage[caption=false,font=footnotesize]{subfig}
\usepackage[hidelinks]{hyperref} 

\usepackage{pgfplots,tikz}
\pgfplotsset{compat=1.18}
\usetikzlibrary{
  arrows, arrows.meta, automata, backgrounds, calc, calligraphy,
  decorations, decorations.pathreplacing, fit, patterns, petri,
  plotmarks, positioning, shapes.geometric, shapes.misc, spy
}
\definecolor{figred}{rgb}{0.60,0.00,0.00}
\definecolor{figblue}{rgb}{0.00,0.20,0.60}
\definecolor{figgold}{rgb}{0.75,0.55,0.00}
\newcommand{\legentry}[2]{\tikz[baseline=-0.5ex]{%
  \draw[#1, line width=1.2pt] (0,0) -- (12pt,0);
  \draw[#1, line width=0.6pt] plot[mark=#2, mark size=1.8pt,
        mark options={fill=white, solid}] coordinates {(6pt,0)};}}

\newcolumntype{Y}{>{\hsize=.75\hsize}X}
\newcolumntype{Z}{>{\hsize=1.5\hsize}X}

\theoremstyle{remark}

\newcommand{\calCN}{{\cal CN}}

\newcommand{\calK}{{\cal K}}
\newcommand{\calH}{{\cal H}}

\newcommand{\calM}{{\cal M}}

\newcommand{\calS}{{\cal S}}
\newcommand{\calU}{{\cal U}}

\newcommand{\ds}{\displaystyle}

\newcommand{\ba}{\mathbf{a}}

\newcommand{\bd}{\mathbf{d}}
\newcommand{\bg}{\mathbf{g}}
\newcommand{\bh}{\mathbf{h}}
\newcommand{\bp}{\mathbf{p}}
\newcommand{\bq}{\mathbf{q}}
\newcommand{\br}{\mathbf{r}}
\newcommand{\bs}{\mathbf{s}}
\newcommand{\bw}{\mathbf{w}}
\newcommand{\bx}{\mathbf{x}}
\newcommand{\by}{\mathbf{y}}
\newcommand{\bz}{\mathbf{z}}

\newcommand{\bzero}{\mathbf{0}}

\newcommand{\bA}{\mathbf{A}}

\newcommand{\bC}{\mathbf{C}}
\newcommand{\bD}{\mathbf{D}}

\newcommand{\bF}{\mathbf{F}}
\newcommand{\bG}{\mathbf{G}}
\newcommand{\bH}{\mathbf{H}}
\newcommand{\bI}{\mathbf{I}}

\newcommand{\bQ}{\mathbf{Q}}

\newcommand{\bS}{\mathbf{S}}
\newcommand{\bU}{\mathbf{U}}
\newcommand{\bV}{\mathbf{V}}

\newcommand{\bX}{\mathbf{X}}
\newcommand{\bY}{\mathbf{Y}}
\newcommand{\bZ}{\mathbf{Z}}

\newcommand{\bbC}{\mathbb{C}}

\newcommand{\test}{{\underset{H_0}{\overset{H_1}\gtrless}}}
\newcommand{\norm}[1]{\left\lVert#1\right\rVert}

\makeatletter
\g@addto@macro\titlefont{\centering\hyphenpenalty=10000\exhyphenpenalty=10000}
\makeatother

\makeatletter
\renewcommand\subsubsection{\@startsection{subsubsection}{3}{\z@}%
  {1.5ex \@plus 0.3ex \@minus 0.1ex}
  {0.5ex \@plus 0.1ex}
  {\normalfont\normalsize\itshape}}
\makeatother

\begin{document}
\receiveddate{XX Month, XXXX}
\reviseddate{XX Month, XXXX}
\accepteddate{XX Month, XXXX}
\publisheddate{XX Month, XXXX}
\currentdate{23 December, 2026}
\doiinfo{OJCOMS.2024.011100}

\title{Joint Detection and 3D Position--Velocity Estimation in Cluttered OFDM-Based Cell-Free Massive MIMO ISAC}

\author{MARYAM DARABI\IEEEauthorrefmark{1,2} \IEEEmembership{(Student Member, IEEE)}, SERGI LIESEGANG \IEEEauthorrefmark{3,4}\IEEEmembership{(Member, IEEE)}, EMANUELE GROSSI\IEEEauthorrefmark{2,1} \IEEEmembership{(Senior Member, IEEE)}, AND STEFANO BUZZI\IEEEauthorrefmark{2,1}
\IEEEmembership{(Fellow, IEEE)}}
\affil{Consorzio Nazionale Interuniversitario per le Telecomunicazioni (CNIT), 43124 Parma, Italy}
\affil{Department of Electrical and Information Engineering, University of Cassino and Southern Lazio, 03043 Cassino, Italy}
\affil{SECOM Group, University of the Balearic Islands, 07122 Palma, Spain}
\affil{Artificial Intelligence Research Institute (IAIB), University of the Balearic Islands, 07122 Palma, Spain}
\corresp{CORRESPONDING AUTHOR: S. Buzzi (e-mail: buzzi@unicas.it).}
\authornote{The work of M. Darabi and S. Buzzi was supported by the European Commission through the Horizon Europe MSCA Doctoral Network project  ISLANDS (grant agreement no. 101120544).}
\markboth{Joint Detection and 3D Position–Velocity Estimation in Cluttered OFDM-Based Cell-Free Massive MIMO ISAC}{DARABI \textit{et al.}}

\begin{abstract}
This paper investigates joint target detection and three-dimensional (3D) position and velocity estimation in an orthogonal frequency-division multiplexing (OFDM)-based cell-free massive MIMO network supporting integrated sensing and communication (ISAC). The distributed access points (APs) operate in a multistatic sensing configuration with user-target-centric association. Two detectors based on the generalized likelihood ratio test (GLRT) are derived under different assumptions on the available clutter information. The first exploits knowledge of the clutter covariance matrix, while the second treats the clutter channel as an unknown deterministic parameter and removes its contribution through subspace projection. For the latter, we relate the available sensing degrees of freedom to the rank of the transmitted signal matrix and show that, under the considered clutter model, stationary targets cannot be distinguished from environmental clutter. The target position and velocity are jointly estimated by maximizing the GLRT statistic through a six-dimensional particle swarm optimization algorithm. Numerical results illustrate how detection and estimation performance depend on the observation interval, signal bandwidth, and spatial distribution of the APs. In particular, results show that for a fixed antenna and transmit power budget, distributing antennas across geographically separated APs can substantially improve velocity estimation accuracy despite yielding a lower sensing signal-to-clutter-plus-noise ratio. Finally, we investigate the impact of power allocation and AP role assignment on communication and sensing performance, showing that, in the considered scenarios, communication signals alone can provide effective target illumination.
\end{abstract}


\maketitle

\section{INTRODUCTION} \label{sec:1}
\IEEEPARstart{I}{n}tegrated sensing and communication (ISAC) 
is expected to play an important role in future wireless networks, 
enabling the communication infrastructure to support sensing 
functionalities alongside conventional data transmission 
\cite{liu2022integrated,liu2023seventy}. In several ISAC 
applications, such as autonomous navigation and unmanned aerial 
vehicle monitoring, detecting a moving target is only the first 
step, as knowledge of its position and velocity in 
three-dimensional (3D) space is also required. Conventional 
cellular architectures have limitations in supporting these 
functionalities. On the communication side, inter-cell 
interference can significantly degrade the quality of service 
(QoS) experienced by cell-edge users. On the sensing side, 
relying on a single base station (BS) limits spatial diversity 
and the available sensing degrees of freedom (DoFs) 
\cite{darabi2026joint,wang2025cooperative}. In particular, 
a monostatic Doppler measurement provides information only 
about the radial component of the target velocity, rather than 
its full 3D velocity vector.

Cell-free massive multiple-input multiple-output (CF-mMIMO) 
\cite{buzzi2026user} provides a natural network architecture 
for supporting ISAC. In CF-mMIMO networks, geographically 
distributed access points (APs), connected to a central 
processing unit (CPU), cooperatively serve user equipment 
(UEs) without relying on conventional cell boundaries. 
Besides the well-known benefits in terms of communication 
coverage and QoS \cite{demir2021foundations}, the spatial 
distribution of the APs offers additional opportunities for 
sensing through multistatic operation 
\cite{fan2024power,zeng2025multi}. In particular, different 
transmit--receive AP pairs observe different projections of 
the same target velocity vector. Provided that the network 
geometry offers sufficiently diverse sensing perspectives, 
these observations can be jointly exploited to recover the 
target's 3D velocity. The spatial macro-diversity inherent 
in CF-mMIMO architectures is thus particularly attractive 
for applications requiring accurate target state estimation.

As for waveform design, orthogonal frequency-division 
multiplexing (OFDM) is a natural choice for ISAC 
\cite{wang2025cooperative}, given its widespread adoption 
in current wireless communication standards, its suitability 
for frequency-selective propagation environments, and its 
flexibility in resource allocation. From a sensing perspective, 
OFDM provides a convenient time--frequency signal structure 
for delay and Doppler estimation 
\cite{liu2022integrated}. Under the assumption of negligible 
inter-carrier interference, the propagation delay determines 
the phase evolution across subcarriers, whereas the Doppler 
shift determines the phase evolution across successive OFDM 
symbols. In a multistatic architecture, the bistatic delays 
depend on the target position, while the bistatic Doppler 
shifts depend on both its position and velocity. Jointly 
exploiting these relationships across multiple AP pairs 
allows the physical state of the target to be estimated 
directly from the received signals.

A major challenge in exploiting the sensing capabilities of 
distributed networks is the presence of environmental clutter, 
i.e., undesired signal components originating from reflections 
and scattering by objects other than the target of interest 
\cite{behdad2024multi}. In a multistatic network, the sensing 
receivers collect not only target echoes but also contributions 
from other propagation paths between transmitting and receiving 
APs. The design of a suitable detector depends on the information 
available about these propagation paths. When the statistical 
properties of the clutter channel are known \textit{a priori}, 
they can be exploited in the detection process. Otherwise, 
the clutter channel can be treated as an unknown nuisance 
parameter and its contribution removed from the received 
observations. However, the latter approach may also remove 
part of the useful target echo, depending on the transmitted 
signals, the observation interval, and the target motion.

In this paper, we investigate joint target detection and 
3D position--velocity estimation in an OFDM-based CF-mMIMO 
ISAC network employing user-target-centric (UTC) AP 
association \cite{liesegang2025scalable}. Environmental 
clutter is modeled through the non-line-of-sight (NLoS) 
channel components between transmitting and sensing-receiving 
APs. Two detectors based on the generalized likelihood 
ratio test (GLRT) are derived under different assumptions 
regarding the available knowledge of the clutter channel. 
The resulting detection statistics are then exploited to 
jointly estimate the target's 3D position and velocity. 
We also investigate how the network geometry and the 
allocation of resources between communication and sensing 
(C\&S) affect the performance of both functionalities. 
Preliminary results on target detection and 3D velocity 
estimation under clutter-free conditions were presented in 
\cite{darabi2026joint}, while a comparison between co-located 
and distributed MIMO deployments for OFDM-based ISAC was 
reported in \cite{darabi2026comparison}. The present work 
builds upon these studies by addressing joint detection 
and 3D position--velocity estimation in the presence of 
clutter and investigating the interplay between clutter 
suppression, network geometry, and sensing performance.

\subsection{State of the Art} \label{sec:1.1}

Table~\ref{tab:1} summarizes representative contributions to 
target detection and parameter estimation in ISAC systems. 
The comparison focuses on the network architecture, the 
detection and estimation methods, the physical parameters 
estimated from the received echoes, and the treatment of 
environmental clutter. Of particular relevance to the 
present work is the distinction between estimating the 
radial velocity of a target and recovering its complete 
velocity vector from spatially distributed observations.

\begin{table*}[!t]
\centering
\caption{Comparison of Related Works on ISAC Detection 
and Target Parameter Estimation}
\label{tab:1}
\footnotesize
\begin{tabularx}{\textwidth}{c c Y Y X X X Z}
\toprule
\textbf{Year} & 
\textbf{Ref} & 
\textbf{Architecture} & 
\textbf{Sensing Setup} & 
\textbf{Detection Method} & 
\textbf{Estimation Method} & 
\textbf{Estimated Target Parameters} & 
\textbf{Clutter Handling} \\
\midrule

2023 & \cite{delamou2023deep} 
& Single BS & Monostatic 
& Peak-finding 
& CNN-based 
& Range, radial velocity 
& Not modeled \\[2pt]

2024 & \cite{xiao2024novel} 
& Single BS & Monostatic 
& CA-CFAR 
& 3D-DFT 
& Angle, range, radial velocity 
& Not modeled \\[2pt]

2024 & \cite{luo2024integrated} 
& Single BS & Monostatic 
& MSJD 
& FFT-based ADSE 
& Angle, range, radial velocity 
& Slow-time averaging \\[2pt]

2024 & \cite{keskin2024integrated} 
& Single BS & Monostatic 
& GLRT + CFAR 
& GLRT-based search 
& Angle, range, radial velocity 
& Not explicitly modeled \\[2pt]

2024 & \cite{behdad2024multi} 
& CF-mMIMO & Multistatic 
& MAPRT 
& -- 
& -- 
& MAP-based clutter estimation \\[2pt]

2025 & \cite{singh2025target} 
& CF-MIMO & Multistatic 
& MAPRT 
& -- 
& -- 
& Known-channel subtraction \\[2pt]

2026 & \cite{liesegang2025scalable} 
& CF-mMIMO & Multistatic 
& GLRT 
& Target tracking 
& Target location 
& Clutter-plus-noise covariance \\[2pt]

2026 & \cite{wang2025cooperative} 
& CF-MIMO & Multistatic 
& -- 
& Distributed deep learning 
& 2D position and velocity 
& Learning-based mitigation \\[2pt]

2026 & \cite{wang2026joint} 
& Single BS & Monostatic 
& Multi-peak finding 
& Coarse-to-fine estimation 
& Angle, range, radial velocity 
& Not modeled \\[2pt]

2026 & \cite{jiang2026graph} 
& CF-MIMO & Multistatic 
& -- 
& Graph learning and CNN 
& 2D position and velocity 
& Learning-based mitigation \\[2pt]

2026 & \cite{xia2026joint} 
& CF-MIMO & Multistatic 
& -- 
& MLE 
& 2D position and velocity 
& Gaussian clutter-plus-noise \\[2pt]

2026 & \cite{zhang2026cooperative} 
& Multi-cell & Bistatic 
& -- 
& CP decomposition + MST fusion 
& 3D position and velocity (sequential) 
& Beamforming-based suppression \\[2pt]

2026 & \cite{darabi2026joint} 
& CF-mMIMO & Multistatic 
& GLRT 
& Grid search, gradient-based and PSO 
& 3D velocity 
& Not modeled \\[2pt]

2026 & \cite{femenias2026joint} 
& CF-mMIMO & Multistatic 
& MAPRT and GLRT 
& PSO + BFGS refinement 
& 3D position and velocity (joint) 
& Statistical and deterministic 
clutter modeling \\[2pt]

\midrule

\multicolumn{2}{c}{\textbf{This work}} 
& CF-mMIMO & Multistatic 
& GLRT 
& PSO-based MLE 
& \textbf{3D position and velocity (joint)} 
& Covariance whitening (CAN) or 
subspace projection (CAU) \\

\bottomrule

\multicolumn{8}{p{0.98\textwidth}}{\scriptsize 
\textit{Acronyms:} 
CNN (convolutional neural network), 
CA-CFAR (cell-averaging constant false alarm rate), 
DFT (discrete Fourier transform), 
FFT (fast Fourier transform), 
MSJD (multi-subcarrier joint detection), 
ADSE (angle-Doppler spectrum estimation), 
MAPRT (maximum a posteriori ratio test), 
GLRT (generalized likelihood ratio test), 
MLE (maximum likelihood estimation), 
CP (CANDECOMP/PARAFAC), 
MST (minimum spanning tree), 
PSO (particle swarm optimization), 
BFGS (Broyden--Fletcher--Goldfarb--Shanno), 
CAN (clutter as additional noise), 
CAU (clutter as unknown). 
A dash indicates that the corresponding task is not 
explicitly addressed.}
\end{tabularx}
\end{table*}

Target detection and parameter estimation in ISAC have 
been extensively studied for single-BS monostatic 
architectures 
\cite{delamou2023deep,wang2026joint,xiao2024novel,
zhang2024integrated,luo2024integrated,keskin2024integrated}. 
In \cite{xiao2024novel}, joint angle, range, and radial 
velocity estimation is performed in a full-duplex 
MIMO-OFDM system by exploiting the angle-delay-Doppler 
structure of the received echoes. Environmental clutter 
is explicitly considered in \cite{luo2024integrated}, 
where clutter suppression is combined with target 
detection and parameter estimation. The authors of 
\cite{keskin2024integrated} develop a GLRT-based sensing 
algorithm for MIMO systems employing orthogonal time 
frequency space (OTFS) modulation. Their approach exploits 
inter-symbol and inter-carrier interference to extend 
the unambiguous range and Doppler intervals beyond those 
achievable with conventional processing. More recently, 
\cite{wang2026joint} has proposed a coarse-to-fine 
procedure for delay, Doppler, and angle estimation, 
followed by multi-target localization. These studies 
provide different solutions to the problem of extracting 
sensing parameters from a single observation site, but 
do not exploit the spatial diversity of a distributed 
network to recover the full target velocity vector.

Cooperation among geographically separated BSs opens up 
further possibilities for target detection and estimation. 
Several aspects of cooperative multicell ISAC, including 
interference management, coordinated beamforming, and 
clutter suppression, have been investigated in 
\cite{meng2024network,babu2024precoding,aikoun2026clutter}. 
Of particular interest to the present study is 
\cite{zhang2026cooperative}, where cooperative bistatic 
sensing is employed to estimate the 3D position and 
velocity of multiple low-altitude targets. The proposed 
method first extracts range, Doppler, and angular 
information from individual bistatic links through 
tensor decomposition and subsequently combines these 
estimates at a CPU. Clutter is suppressed through 
beamforming design. A joint detection and localization 
approach for moving targets in multicell ISAC systems 
is developed in \cite{zhang2026jointmoving}, where the 
target state is estimated directly from the received 
baseband signals. The authors also address partially 
connected networks through an expectation-maximization 
algorithm and derive a Cram\'er--Rao lower bound (CRLB) 
for the estimation problem.

The integration of sensing into CF-mMIMO networks has 
been investigated from several perspectives, including 
network scalability \cite{buzzi2024scalability} and 
the achievable communication--sensing performance region 
\cite{mao2024communication}. Target detection in 
distributed architectures has received particular 
attention 
\cite{behdad2024multi,liesegang2025scalable,
sakhnini2022target,singh2025target}. 
In \cite{behdad2024multi}, a maximum a posteriori ratio 
test (MAPRT) detector is developed in the presence of 
clutter and imperfect channel state information (CSI). 
The work in \cite{liesegang2025scalable} introduces a 
scalable framework for multi-target detection and 
tracking based on UTC association, GLRT-based detection, 
and fractional power allocation. These studies address 
the detection problem and its integration with the 
communication functionality, but do not explicitly 
consider the joint estimation of target position and 
velocity from the wideband delay-Doppler response.

Position and velocity estimation in CF-ISAC networks 
has been addressed using both learning-based and 
model-based approaches. In \cite{wang2025cooperative}, 
the authors propose a distributed vector-quantized 
variational autoencoder that allows the receiving APs 
to compress and quantize their observations locally 
before forwarding them to the CPU. The target's 2D 
position and velocity are then jointly estimated from 
the compressed observations, considerably reducing the 
fronthaul signaling requirements. A graph-learning 
approach is developed in \cite{jiang2026graph}, where 
AP mode selection, user association, precoding, and 
target parameter estimation are addressed within an 
end-to-end learning framework. In contrast, 
\cite{xia2026joint} adopts a model-based approach, 
formulating the maximum likelihood estimation (MLE) 
problem for joint 2D position and velocity estimation 
and deriving closed-form CRLBs. In that work, residual 
clutter is included in an additive Gaussian disturbance 
model.

Finally, in a study developed in parallel with the 
present work \cite{femenias2026joint}, joint target 
detection and 3D position--velocity estimation are 
investigated within a scalable CF-mMIMO-OFDM architecture. 
That study develops MAPRT- and GLRT-based formulations 
for sensing observations collected across multiple 
resource blocks and time slots, derives conditional 
CRLBs, and employs a gradient-based refinement of the 
target state estimates. Particular attention is devoted 
to scalability, the allocation of time-frequency 
resources for sensing, and the design of communication 
and sensing precoders. The focus of the present work 
is different. Here, we investigate the implications of 
the available clutter information for GLRT-based 
detection and estimation, characterizing the conditions 
under which target information survives clutter 
suppression. We also examine how the distribution of 
a fixed antenna and transmit power budget across the 
network affects sensing SCNR and 3D velocity 
estimation accuracy, and how the introduction of 
dedicated sensing streams influences clutter 
cancellation.

\subsection{Contributions} \label{sec:1.2}

This paper investigates joint target detection and 3D 
position--velocity estimation in an OFDM-based multistatic 
UTC CF-mMIMO network. Particular attention is devoted to 
the impact of environmental clutter, the structure of the 
transmitted signals, and the geometry of the distributed 
sensing links on detection and estimation performance. 
The main contributions of the paper are as follows:

\begin{enumerate}

\item We derive closed-form expressions for the GLRT 
statistics under two different assumptions on the available 
clutter information. In the clutter as additional noise 
(CAN) model, the detector exploits knowledge of the clutter 
covariance matrix, whereas in the clutter as unknown (CAU) 
model, the clutter channel is treated as an unknown 
deterministic nuisance parameter and its contribution is 
removed through subspace projection. For the latter model, 
we characterize the dimension of the observation space 
remaining after clutter cancellation as a function of the 
rank of the transmitted signal matrix and the number of 
OFDM symbols. We also show that, under the considered 
clutter channel model, a stationary target cannot be 
distinguished from environmental clutter, regardless of its 
radar cross-section. The two detectors are compared in 
terms of detection probability, estimation accuracy, and 
computational complexity.

\item We formulate joint target position and velocity 
estimation as a six-dimensional optimization problem 
based on the derived GLRT statistics. Rather than 
estimating the delay and Doppler shift of each bistatic 
link separately, we exploit their dependence on the 
common target state and directly estimate the target's 
3D intra-cell position offset and 3D velocity. Particle 
swarm optimization (PSO) is employed to solve the 
resulting non-convex optimization problem. We quantify 
the improvement in velocity estimation accuracy over 
a velocity-only estimator that assumes the target to 
be located at the center of the inspected radar cell, 
and investigate the effect of the OFDM bandwidth on 
position estimation accuracy.

\item We investigate the role of network geometry in 
3D velocity estimation. A geometric Doppler sensitivity 
metric is introduced to explain the different estimation 
accuracies of the horizontal and vertical velocity 
components and to assess the impact of AP heights. 
Furthermore, keeping the total number of antennas and 
the aggregate transmit power fixed, we compare network 
deployments with different degrees of antenna concentration. 
Our results show that concentrating antennas at fewer 
APs improves the sensing signal-to-clutter-plus-noise 
ratio (SCNR), but may substantially degrade 3D velocity 
estimation accuracy. This highlights the importance of 
spatial macro-diversity, rather than array gain alone, 
in the design of distributed sensing networks.

\item We investigate the trade-offs between communication 
and sensing (C\&S) performance under different power 
allocation policies and assignments of APs to 
communication-only transmission, joint ISAC transmission, 
and sensing reception. Communication performance is 
evaluated through a lower bound on the achievable 
downlink data rate. The numerical results show that, 
in the considered scenarios, communication signals alone 
can provide effective target illumination. Moreover, 
introducing dedicated sensing streams may enlarge the 
clutter subspace in the CAU model, partially offsetting 
the benefits of additional target illumination.

\end{enumerate}

\subsection{Organization} \label{sec:1.3}

The remainder of this paper is organized as follows. 
Section~\ref{sec:2} introduces the system model, 
while Section~\ref{sec:3} derives a lower bound on the 
achievable downlink data rate. Section~\ref{sec:4} 
formulates the joint detection and estimation problem, 
and Section~\ref{sec:5} develops the corresponding 
detectors and the target state estimation algorithm. 
Numerical results are presented and discussed in 
Section~\ref{sec:6}, and concluding remarks are given 
in Section~\ref{sec:7}.

\subsection{Notation} \label{sec:1.4}

Scalars, vectors, and matrices are denoted by italic, 
boldface lowercase, and boldface uppercase letters, 
respectively. The symbols $\mathbf{0}_m$ and $\mathbf{I}_m$ 
denote the all-zero vector of length $m$ and the 
$m \times m$ identity matrix, respectively, whereas 
$\mathbb{R}^{m \times n}$ and $\mathbb{C}^{m \times n}$ 
denote the spaces of real- and complex-valued 
$m \times n$ matrices. Complex conjugation, transpose, 
Hermitian transpose, matrix inversion, and the 
Moore--Penrose pseudoinverse are denoted by 
$(\cdot)^{*}$, $(\cdot)^{\mathrm{T}}$, 
$(\cdot)^{\mathrm{H}}$, $(\cdot)^{-1}$, and 
$(\cdot)^{\dagger}$, respectively. The trace, rank, 
and expectation operators are denoted by 
$\mathrm{tr}(\cdot)$, $\mathrm{rank}(\cdot)$, and 
$\mathbb{E}[\cdot]$, respectively. The operator 
$\mathrm{vec}(\cdot)$ stacks the columns of a matrix 
into a vector, $\mathrm{mat}(\cdot)$ arranges a collection 
of vectors as the columns of a matrix, and 
$\mathrm{blkdiag}(\cdot)$ constructs a block-diagonal 
matrix from its arguments. The Kronecker and Hadamard 
products are denoted by $\otimes$ and $\odot$, 
respectively. The Euclidean norm is denoted by 
$\|\cdot\|$, while $|\cdot|$ denotes either the absolute 
value of a scalar or the cardinality of a set. 
The operator $\Re\{\cdot\}$ extracts the real part 
of its argument. Finally, $\lfloor\cdot\rfloor$ denotes 
the floor function, $\lfloor\cdot\rceil$ denotes rounding 
to the nearest integer, $\delta(\cdot)$ is the Dirac 
delta function, and $\mathcal{CN}(\cdot,\cdot)$ and 
$\mathcal{U}[a,b]$ denote the circularly symmetric 
complex Gaussian distribution and the uniform 
distribution over $[a,b]$, respectively.

\section{System Model} \label{sec:2}
In this work, an OFDM-ISAC-enabled CF-mMIMO network is considered, in which a total of $M$ APs, each equipped with $N_a$ antennas, are distributed across the coverage area. The APs cooperatively serve $K$ single-antenna UEs and a moving target located within the service region. Following the CF literature \cite{demir2021foundations,buzzi2017cell,buzzi2017user}, we assume that all APs are connected to a common CPU through a high-capacity fronthaul link and are perfectly synchronized \footnote{Synchronization imperfections in CF-ISAC systems are studied in \cite{xiu2026robust}. However, this falls outside the scope of the present work and is left for future investigation.}.

To avoid the hardware complexity associated with full‑duplex operation, we employ a multistatic sensing setup in which APs are divided into transmit and receive roles \cite{chu2023integrated,behdad2022power,sun2025performance}. We then adopt time‑division duplexing, wherein uplink (UL) and downlink (DL) transmissions occupy the same frequency band and are instead separated in time \cite{buzzi2017cell}. Within this framework, transmit APs (tAPs) collaborate in UL training, UL/DL data transmission, and sensing beamforming, whereas receive APs (rAPs) focus solely on acquiring target echoes and detecting UL data. We denote the sets of tAPs and rAPs by \mbox{$\cal{M}^{\rm tx}$} and \mbox{$\cal{M}^{\rm rx}$}, respectively, with \mbox{$\cal{M}^{\rm tx} \cup \cal{M}^{\rm rx} = \cal{M}$} and {\mbox{$|{\cal{M}}|=M$}}.

\begin{figure}[t]
    \centering
    \begin{tikzpicture}[
    font=\fontsize{8.5pt}{10pt}\selectfont,
    scale=1.0, every node/.style={transform shape},
    ap tower/.pic={
        \draw[thick, #1] (-0.155,0) -- (-0.05,0.62) -- (0.05,0.62) -- (0.155,0) -- cycle;
        \draw[thick, #1] (-0.105,0.31) -- (0.105,0.31);
        \fill[#1] (0,0.665) circle (2.1pt);
    },
    ue icon/.pic={
        \draw[thick, black!85, fill=white, rounded corners=1.4pt] (-0.12,0) rectangle (0.12,0.36);
        \draw[fill=black!10, draw=black!70] (-0.09,0.066) rectangle (0.09,0.306);
        \fill[black!85] (0,0.034) circle (0.9pt);
    },
    uav icon/.pic={
        \draw[thick, blue!70!black] (-0.15,0.06) -- (0.15,-0.06);
        \draw[thick, blue!70!black] (-0.15,-0.06) -- (0.15,0.06);
        \fill[blue!70!black] (-0.05,-0.035) rectangle (0.05,0.035);
        \draw[thick, blue!70!black] (-0.15,0.06) ellipse (0.075 and 0.02);
        \draw[thick, blue!70!black] (0.15,0.06) ellipse (0.075 and 0.02);
        \draw[thick, blue!70!black] (-0.15,-0.06) ellipse (0.075 and 0.02);
        \draw[thick, blue!70!black] (0.15,-0.06) ellipse (0.075 and 0.02);
    },
    fronthaul/.style={densely dotted, thick, olive!70!black},
    sensing tx/.style={-{Stealth[length=4.5pt]}, thick, orange!85!black},
    sensing rx/.style={-{Stealth[length=4.5pt]}, thick, green!55!black},
    comm link/.style={{Stealth[length=4pt]}-{Stealth[length=4pt]}, dashed, thick, orange!85!black},
    set boundary/.style={dashed, semithick, black!75}
]

\definecolor{tapcol}{RGB}{204, 85, 0}
\definecolor{rapcol}{RGB}{34, 139, 34}

\draw[densely dashed, thick, blue!60!black] (-4.1,-2.65) rectangle (4.1,3.55);

\begin{scope}[shift={(-3.90, 3.30)}]
    \draw[sensing tx] (0,0) -- (0.42,0) node[right, black] {Sensing Tx};
    \draw[sensing rx] (0,-0.32) -- (0.42,-0.32) node[right, black] {Sensing Rx};
    \draw[comm link] (0,-0.64) -- (0.42,-0.64) node[right, black] {Comm. Link};
    \draw[fronthaul] (0,-0.96) -- (0.42,-0.96) node[right, black] {Fronthaul};
\end{scope}

\begin{scope}[shift={(0.65, 2.35)}]
    \fill[cyan!10] (-2.5,-0.55) -- (1.9,-0.55) -- (2.9,0.65) -- (-1.5,0.65) -- cycle;
    \draw[cyan!45, semithick] (-2.5,-0.55) -- (1.9,-0.55) -- (2.9,0.65) -- (-1.5,0.65) -- cycle;

    \fill[blue!14] (-2.5,-0.55) -- (-0.3,-0.55) -- (0.2,0.05) -- (-2.0,0.05) -- cycle;
    \draw[blue!60!black, semithick] (-2.5,-0.55) -- (-0.3,-0.55) -- (0.2,0.05) -- (-2.0,0.05) -- cycle;

    \draw[cyan!55, dashed, semithick] (-0.3,-0.55) -- (0.7,0.65);
    \draw[cyan!55, dashed, semithick] (-2.0,0.05) -- (2.4,0.05);

    \coordinate (pi_center) at (-1.15, -0.25);
    \fill[black] (pi_center) circle (1.6pt);
    \draw[black, thin] ($(pi_center)+(-2.5pt,0)$) -- ($(pi_center)+(2.5pt,0)$);
    \draw[black, thin] ($(pi_center)+(0,-2.5pt)$) -- ($(pi_center)+(0,2.5pt)$);
    \node[above right=-1pt and 2pt of pi_center, black] {$\mathbf{p}_i$};

    \coordinate (target) at (-1.75, -0.10);
    \pic at (target) {uav icon};
    \node[above=2pt of target, black] {Target};

    \node[anchor=east, black] at (2.85, 0.85) {Surveillance Area};
\end{scope}

\draw[thick, olive!70!black, fill=yellow!16]
    (-0.85,-2.30) -- (0.85,-2.30) -- (0.85,-1.65) -- (0.45,-1.30) -- (-0.45,-1.30) -- (-0.85,-1.65) -- cycle;
\node[black] at (0,-1.85) {CPU};

\coordinate (tap_m) at (-3.25, -1.85);
\pic at (tap_m) {ap tower={tapcol}};
\node[anchor=north east, black, inner sep=1pt] at ($(tap_m)+(0.06,-0.04)$) {tAP $m$};

\coordinate (tap_s1) at (-2.50, 0.15);
\pic at (tap_s1) {ap tower={tapcol}};
\coordinate (tap_s2) at (-1.50, -0.60);
\pic at (tap_s2) {ap tower={tapcol}};

\coordinate (rap_1) at (-0.25, 0.05);
\pic at (rap_1) {ap tower={rapcol}};
\coordinate (rap_2) at (0.80, 0.55);
\pic at (rap_2) {ap tower={rapcol}};

\coordinate (tap_k1) at (1.95, 0.20);
\pic at (tap_k1) {ap tower={tapcol}};
\coordinate (tap_k2) at (2.15, -1.10);
\pic at (tap_k2) {ap tower={tapcol}};

\coordinate (ue_m1) at (-2.40, -2.25);
\coordinate (ue_m2) at (-2.02, -1.62);
\pic at (ue_m1) {ue icon};
\pic at (ue_m2) {ue icon};

\coordinate (ue_mid1) at (-1.20, 0.55);
\coordinate (ue_mid2) at (0.40, -0.85);
\pic at (ue_mid1) {ue icon};
\pic at (ue_mid2) {ue icon};

\coordinate (ue_k) at (3.25, -0.60);
\pic at (ue_k) {ue icon};
\node[below=1pt of ue_k, black] {UE $k$};

\draw[set boundary, rotate around={58:(-2.21,-1.76)}] (-2.21,-1.76) ellipse (0.74 and 0.40);
\node[black] at (-1.42, -2.08) {$\mathcal{K}_m$};

\draw[set boundary, rotate around={-37:(-2.00,0.11)}] (-2.00,0.11) ellipse (1.06 and 0.50);
\node[black] at (-2, 0) {$\mathcal{M}_{\mathbf{p}_i}^{\text{tx}}$};

\draw[set boundary, rotate around={25:(0.27,0.60)}] (0.27,0.60) ellipse (0.92 and 0.50);
\node[black] at (0.27, 0.4) {$\mathcal{M}_{\mathbf{p}_i}^{\text{rx}}$};

\draw[set boundary, rotate around={-81:(2.05,-0.15)}] (2.05,-0.15) ellipse (1.08 and 0.42);
\node[black] at (2.62, 0.78) {$\mathcal{M}_k^{\text{tx}}$};

\draw[sensing tx] ($(tap_s1)+(0.05,0.70)$) -- ($(pi_center)+(-0.06,-0.04)$);
\draw[sensing tx] ($(tap_s2)+(0.05,0.70)$) -- ($(pi_center)+(-0.02,-0.06)$);

\draw[sensing rx] ($(pi_center)+(0.04,-0.05)$) -- ($(rap_1)+(0,0.72)$);
\draw[sensing rx] ($(pi_center)+(0.08,-0.02)$) -- ($(rap_2)+(-0.02,0.72)$);

\draw[comm link] ($(tap_m)+(0.14,0.30)$) -- ($(ue_m1)+(-0.16,0.20)$);
\draw[comm link] ($(tap_m)+(0.12,0.42)$) -- ($(ue_m2)+(-0.16,0.20)$);

\draw[comm link] ($(tap_k1)+(0.14,0.36)$) -- ($(ue_k)+(-0.16,0.26)$);
\draw[comm link] ($(tap_k2)+(0.14,0.36)$) -- ($(ue_k)+(-0.16,0.10)$);

\draw[comm link] ($(tap_s1)+(0.14,0.42)$) -- ($(ue_mid1)+(-0.16,0.20)$);

\draw[fronthaul] (tap_m) to[out=-50, in=195] (-0.85, -2.22);
\draw[fronthaul] (tap_s1) to[out=-85, in=165] (-0.85, -1.80);
\draw[fronthaul] (tap_s2) to[out=-85, in=150] (-0.65, -1.48);
\draw[fronthaul] (rap_1) to[out=-85, in=105] (-0.15, -1.30);
\draw[fronthaul] (rap_2) to[out=-90, in=75] (0.15, -1.30);
\draw[fronthaul] (tap_k1) to[out=-95, in=45] (0.55, -1.42);
\draw[fronthaul] (tap_k2) to[out=-105, in=10] (0.85, -1.80);

\end{tikzpicture}
    \caption{ISAC-enabled CF-mMIMO network with UTC configuration.}
    \label{fig:1}
\end{figure}
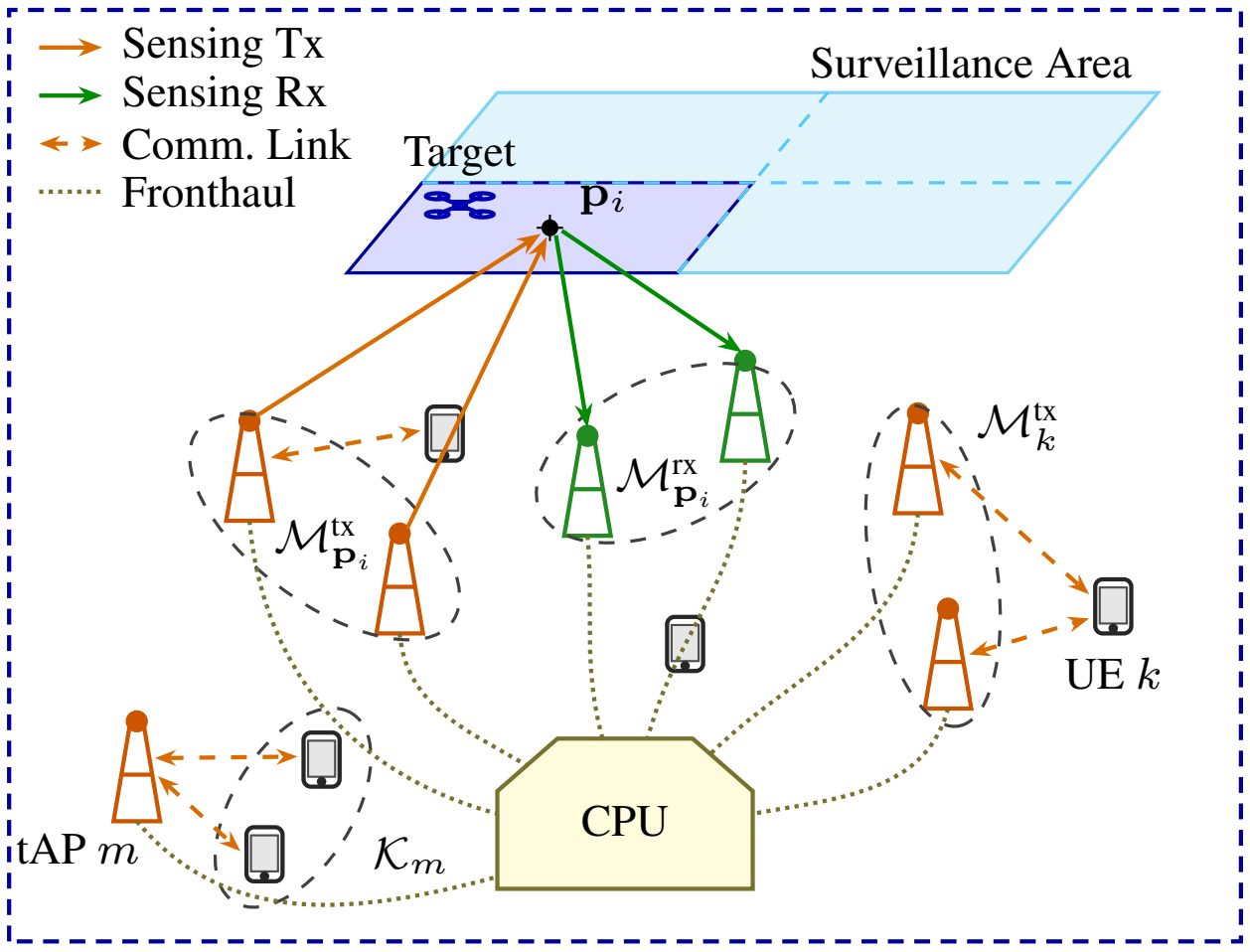

Scalability in CF architectures remains a fundamental challenge, as highlighted in prior analyses \cite{buzzi2024scalability,liesegang2025scalable}. Following the scalability definition introduced in \cite{liesegang2025scalable} for CF-mMIMO ISAC networks, we adopt the UTC association approach that jointly governs the selection of C\&S APs. An example of a UTC configuration for the ISAC-enabled CF-mMIMO network is illustrated in Fig.~\ref{fig:1}.

Under the user-centric approach \cite{buzzi2019user,buzzi2017user}, only a subset of the available tAPs for communication, denoted by \mbox{$\calM_k^{\rm tx} \subset \calM^{\rm tx}$}, will be assigned to UE $k$. Consequently, a given tAP $m$ serves only a subset of UEs, denoted by $\calK_m$.

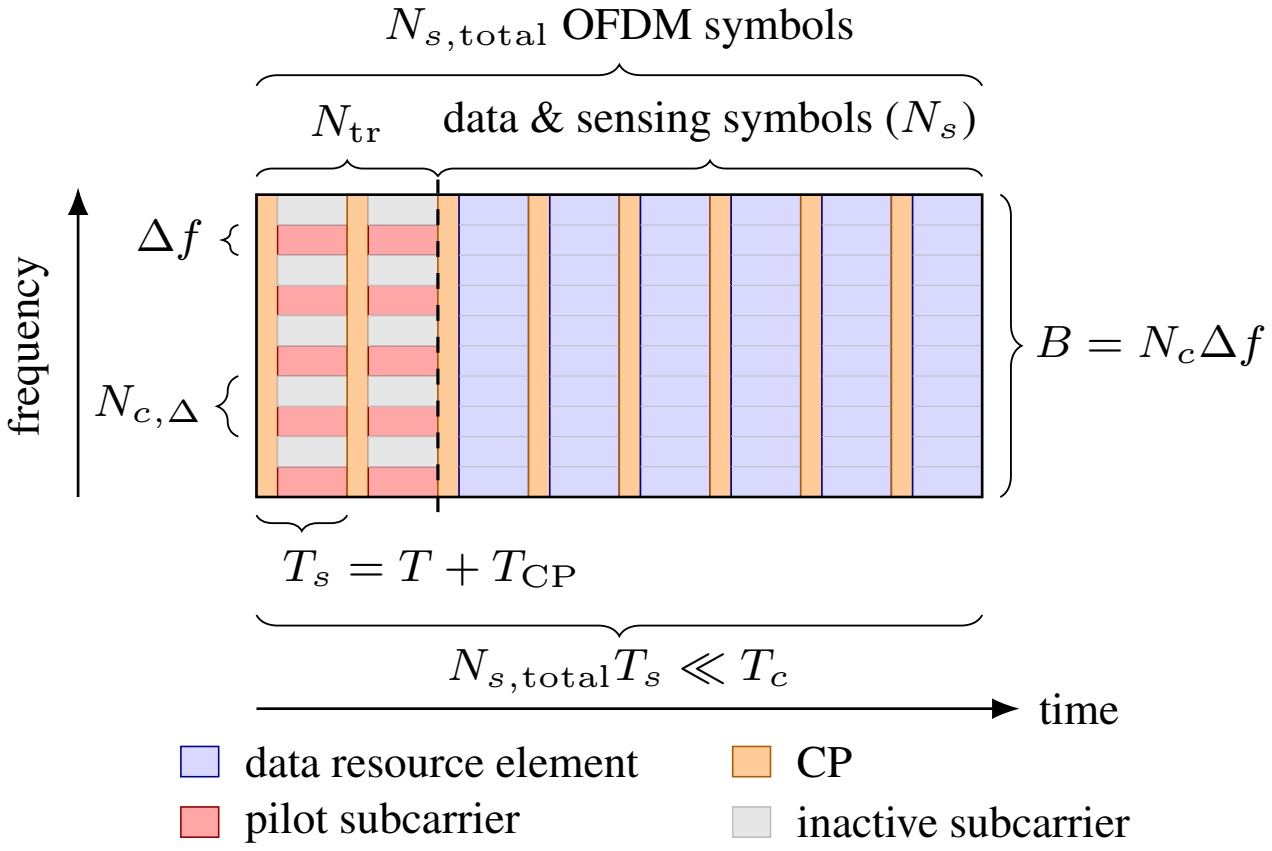
\begin{figure}[t]
    \centering
    \begin{tikzpicture}[
    >=Latex,
    font=\fontsize{8.5pt}{10pt}\selectfont
]

\def\Nc{10}        
\def\Ntrcols{2}    
\def\Ndatacols{6}  
\def\rowH{0.20}    
\def\CPw{0.14}     
\def\Tw{0.46}      
\pgfmathsetmacro{\colW}{\CPw+\Tw}
\pgfmathsetmacro{\gridH}{\Nc*\rowH}
\pgfmathsetmacro{\NsTotal}{\Ntrcols+\Ndatacols}
\pgfmathsetmacro{\gridW}{\NsTotal*\colW}
\pgfmathsetmacro{\trainW}{\Ntrcols*\colW}

\colorlet{cpcolor}{orange!40}
\colorlet{datacolor}{blue!15}
\colorlet{pilotcolor}{red!35}
\colorlet{idlecolor}{gray!20}

\foreach \s in {0,...,1}{
  \pgfmathsetmacro{\xcp}{\s*\colW}
  \pgfmathsetmacro{\xT}{\xcp+\CPw}
  \draw[fill=cpcolor, draw=orange!70!black, line width=0.3pt]
    (\xcp,0) rectangle (\xcp+\CPw,\gridH);
  \foreach \r in {0,2,4,6,8}{
    \pgfmathsetmacro{\yy}{\r*\rowH}
    \draw[fill=pilotcolor, draw=red!60!black, line width=0.25pt]
      (\xT,\yy) rectangle (\xT+\Tw,\yy+\rowH);
  }
  \foreach \r in {1,3,5,7,9}{
    \pgfmathsetmacro{\yy}{\r*\rowH}
    \draw[fill=idlecolor, draw=gray!50, line width=0.25pt]
      (\xT,\yy) rectangle (\xT+\Tw,\yy+\rowH);
  }
}

\foreach \s in {2,...,7}{
  \pgfmathsetmacro{\xcp}{\s*\colW}
  \pgfmathsetmacro{\xT}{\xcp+\CPw}
  \draw[fill=cpcolor, draw=orange!70!black, line width=0.3pt]
    (\xcp,0) rectangle (\xcp+\CPw,\gridH);
  \draw[fill=datacolor, draw=blue!60!black, line width=0.3pt]
    (\xT,0) rectangle (\xT+\Tw,\gridH);
  \foreach \r in {1,...,9}{
    \draw[gray!50, line width=0.2pt] (\xT,\r*\rowH) -- (\xT+\Tw,\r*\rowH);
  }
}

\draw[line width=0.5pt] (0,0) rectangle (\gridW,\gridH);

\draw[dashed, line width=0.6pt] (\trainW,-0.1) -- (\trainW,\gridH+0.1);

\draw[decorate,decoration={brace,amplitude=3pt},line width=0.35pt]
  (-0.12,8*\rowH) -- (-0.12,9*\rowH)
  node[midway,left=3pt]{$\Delta f$};

\draw[decorate,decoration={brace,amplitude=4pt},line width=0.35pt]
  (-0.12,2*\rowH) -- (-0.12,4*\rowH)
  node[midway,left=3pt]{$N_{c,\Delta}$};

\draw[decorate,decoration={brace,amplitude=4pt,mirror},line width=0.35pt]
  (\gridW+0.12,0) -- (\gridW+0.12,\gridH)
  node[midway,right=3pt]{$B = N_c \Delta f$};

\draw[decorate,decoration={brace,amplitude=3pt,mirror},line width=0.35pt]
  (0,-0.12) -- (\colW,-0.12)
  node[midway,below=3pt,anchor=north west,xshift=-0.25cm]{$T_s = T + T_{\mathrm{CP}}$};

\draw[decorate,decoration={brace,amplitude=4pt,mirror},line width=0.35pt]
  (0,-0.78) -- (\gridW,-0.78)
  node[midway,below=3pt]{$N_{s,\mathrm{total}} T_s \ll T_c$};

\draw[decorate,decoration={brace,amplitude=3pt},line width=0.35pt]
  (0,\gridH+0.12) -- (\trainW,\gridH+0.12)
  node[midway,above=3pt]{$N_{\mathrm{tr}}$};
\draw[decorate,decoration={brace,amplitude=3pt},line width=0.35pt]
  (\trainW,\gridH+0.12) -- (\gridW,\gridH+0.12)
  node[midway,above=3pt]{data \& sensing symbols ($N_{s}$)};

\draw[decorate,decoration={brace,amplitude=4pt},line width=0.35pt]
  (0,\gridH+0.72) -- (\gridW,\gridH+0.72)
  node[midway,above=3pt]{$N_{s,\mathrm{total}}$ OFDM symbols};

\draw[->,line width=0.5pt] (-1.18,0) -- (-1.18,\gridH+0.05);
\node[rotate=90,anchor=south] at (-1.25,0.5*\gridH) {frequency};
\draw[->,line width=0.5pt] (0,-1.40) -- (\gridW+0.25,-1.40) node[right]{time};

\draw[fill=datacolor, draw=blue!60!black, line width=0.3pt] (-0.5,-1.85) rectangle (-0.25,-1.65);
\node[right] at (-0.20,-1.75) {data resource element};
\draw[fill=cpcolor, draw=orange!70!black, line width=0.3pt] (3.15,-1.85) rectangle (3.40,-1.65);
\node[right] at (3.45,-1.75) {CP};
\draw[fill=pilotcolor, draw=red!60!black, line width=0.3pt] (-0.5,-2.25) rectangle (-0.25,-2.05);
\node[right] at (-0.20,-2.15) {pilot subcarrier};
\draw[fill=idlecolor, draw=gray!50, line width=0.3pt] (3.15,-2.25) rectangle (3.40,-2.05);
\node[right] at (3.45,-2.15) {inactive subcarrier};

\end{tikzpicture}
    \caption{An example of resource element allocation in the OFDM time-frequency resource grid for different C\&S phases.}
    \label{fig:2}
\end{figure}
In contrast, the target-centric approach restricts the sensing task to subsets of APs. Specifically, the coverage area is partitioned into $S$ non-overlapping sensing zones, each subdivided into a grid of radar cells (see Fig.~\ref{fig:1}). At each processing interval, one cell per zone, centered at spatial coordinates $\bp_i$ for $i = \{1, \dots, S\}$, is inspected, enabling $S$ simultaneous scans across the service area \cite{liesegang2025scalable}. Let $\calM_{\bp_i}$ be the subset of APs assigned to inspect $i$-th radar cell, and by \mbox{$\calS_m \subset \calS$} the subset of regions assigned to tAP $m$, with \mbox{$\vert \calS \vert = S$}. The AP subsets associated with the center cell position $\bp_i$ are $\calM_{\bp_i}^{\rm tx} \triangleq \calM_{\bp_i}\cap \calM^{\rm tx}$ and $\calM_{\bp_i}^{\rm rx} \triangleq \calM_{\bp_i}\cap \calM^{\rm rx}$ with $\calM_{\bp_i} = \calM_{\bp_i}^{\rm tx} \cup \calM_{\bp_i}^{\rm rx}$. The sensing objective is then to determine whether a target (e.g., a drone) is present in $\bp_i$. 
Investigating specific UE-AP and target-AP association rules is beyond the scope of this work; nonetheless, the system formulation imposes no particular association strategy to preserve the generality of the derivations.

We adopt an OFDM waveform as the common modulation framework. 
We neglect inter-carrier interference (ICI) within each 
OFDM symbol, an approximation that is accurate when the 
maximum absolute bistatic Doppler shift $f_{\max}^{\mathrm{d}}$ 
is small compared with the subcarrier spacing $\Delta f$, 
i.e., $f_{\max}^{\mathrm{d}}/\Delta f \ll 1$. \cite{chu2023integrated}
The Doppler-induced phase evolution across successive 
OFDM symbols is, however, explicitly accounted for in 
the sensing channel model.
Given the choice of $\Delta f$, the total bandwidth $B$ allocated jointly to C\&S is discretized into $N_c$ orthogonal subcarriers, i.e., $B = N_c \Delta f$. Each OFDM symbol has a useful duration $T = 1/\Delta f$, to which a cyclic prefix (CP) of duration $T_{\rm CP}$ is appended, yielding a total symbol duration $T_s = T + T_{\rm CP}$. A processing block then comprises $N_{s,\rm total}$ consecutive OFDM symbols, satisfying $N_{s,\rm total}T_s \ll T_c$, where $T_c$ denotes the channel coherence time. This guarantees channel invariance not only within a single symbol but effectively across the entire processing block used for C\&S.

As illustrated in Fig.~\ref{fig:2}, each processing block of $N_{s,\rm total}$ OFDM symbols consists of two main phases. The first $N_{tr}$ symbols are allocated to UL training (detailed in Subsection~\ref{subsec:2.3}), with unused subcarriers left inactive. The remaining $N_s = N_{s,\rm total}- N_{tr}$ symbols\footnote{For simplicity, we focus on DL transmission during this phase and leave UL data transmission for future work.} are dedicated to the dual-purpose C\&S DL transmission introduced in Subsection~\ref{subsec:2.4}. Note that the UL training overhead is incurred once per channel coherence
interval of $N_{\rm coher}=\lfloor T_c/T_s\rfloor\gg N_{s,\rm total}$ OFDM symbols.

\subsection{3D Bistatic Delay and Doppler}\label{subsec:2.1}
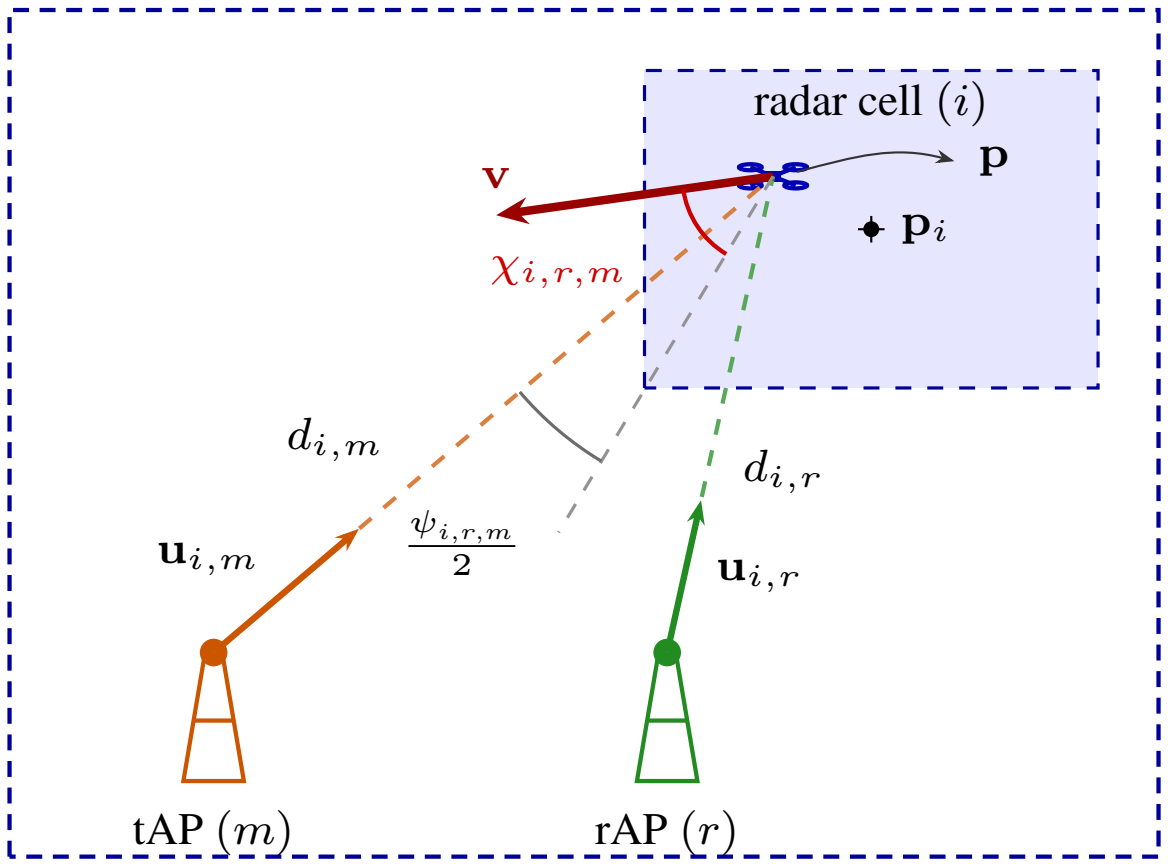
\begin{figure}[t]
    \centering
    \begin{tikzpicture}[
    font=\fontsize{8.5pt}{10pt}\selectfont,   
    scale=1.0, every node/.style={transform shape},
    ap tower/.pic={
        \draw[thick, #1] (-0.20,0) -- (-0.065,0.80) -- (0.065,0.80) -- (0.20,0) -- cycle;
        \draw[thick, #1] (-0.135,0.40) -- (0.135,0.40);
        \fill[#1] (0,0.85) circle (2.6pt);
    },
    uav icon/.pic={
        \draw[thick, blue!70!black] (-0.15,0.06) -- (0.15,-0.06);
        \draw[thick, blue!70!black] (-0.15,-0.06) -- (0.15,0.06);
        \fill[blue!70!black] (-0.05,-0.035) rectangle (0.05,0.035);
        \draw[thick, blue!70!black] (-0.15,0.06) ellipse (0.075 and 0.02);
        \draw[thick, blue!70!black] (0.15,0.06) ellipse (0.075 and 0.02);
        \draw[thick, blue!70!black] (-0.15,-0.06) ellipse (0.075 and 0.02);
        \draw[thick, blue!70!black] (0.15,-0.06) ellipse (0.075 and 0.02);
    }
]

\definecolor{tapcol}{RGB}{204, 85, 0}
\definecolor{rapcol}{RGB}{34, 139, 34}
\definecolor{velcol}{RGB}{153, 0, 0}   
\definecolor{chicol}{RGB}{205, 0, 0}   

\draw[densely dashed, thick, blue!60!black] (-3.8,-2.55) rectangle (3.8,3.05);

\fill[blue!10] (0.40, 0.55) rectangle (3.40, 2.65);
\draw[blue!60!black, dashed, semithick] (0.40, 0.55) rectangle (3.40, 2.65);
\node[black] at (1.90, 2.43) {radar cell $(i)$};

\coordinate (pi_center) at (1.90, 1.60);
\fill[black] (pi_center) circle (1.5pt);
\draw[black, thin] ($(pi_center)+(-2.5pt,0)$) -- ($(pi_center)+(2.5pt,0)$);
\draw[black, thin] ($(pi_center)+(0,-2.5pt)$) -- ($(pi_center)+(0,2.5pt)$);
\node[right=2pt of pi_center, black] {$\mathbf{p}_i$};

\coordinate (target) at (1.25, 1.95);
\pic at (target) {uav icon};

\draw[-{Stealth[length=3.5pt]}, thin, black!80]
    ($(target)+(0.16,0.03)$) to[out=15, in=165] (2.45, 2.05)
    node[right=1pt, black] {$\mathbf{p}$};

\coordinate (tap_base) at (-2.45, -2.05);
\coordinate (tap_top)   at (-2.45, -1.20);
\pic at (tap_base) {ap tower={tapcol}};
\node[below=2pt of tap_base, black] {$\text{tAP } (m)$};

\coordinate (rap_base) at (0.55, -2.05);
\coordinate (rap_top)   at (0.55, -1.20);
\pic at (rap_base) {ap tower={rapcol}};
\node[below=2pt of rap_base, black] {$\text{rAP } (r)$};


\draw[dashed, thick, tapcol!75] (tap_top) -- (target)
    node[pos=0.36, above left=0pt and 2pt, black] {$d_{i,m}$};
\draw[dashed, thick, rapcol!75] (rap_top) -- (target)
    node[pos=0.38, right=3pt, black] {$d_{i,r}$};

\coordinate (uim_tip) at ($(tap_top)!0.26!(target)$);
\draw[-{Stealth[length=4.5pt]}, very thick, tapcol] (tap_top) -- (uim_tip)
    node[midway, above left=-1pt and 1pt, black] {$\mathbf{u}_{i,m}$};

\coordinate (uir_tip) at ($(rap_top)!0.32!(target)$);
\draw[-{Stealth[length=4.5pt]}, very thick, rapcol] (rap_top) -- (uir_tip)
    node[midway, right=2pt, black] {$\mathbf{u}_{i,r}$};

\draw[-{Stealth[length=6pt, width=5pt]}, line width=1.6pt, velcol]
    (target) -- ++(188:1.85) node[above=1pt, velcol] {$\mathbf{v}$};

\draw[dashed, semithick, gray!85] (target) -- ++(238.94:2.75);

\draw[semithick, gray!85!black]
    ($(target)+(220.41:2.20)$) arc (220.41:238.94:2.20);
\node[black] at ($(target)+(229.67:3.18)$) {$\frac{\psi_{i,r,m}}{2}$};

\draw[thick, chicol]
    ($(target)+(188:0.60)$) arc (188:238.94:0.60);
\node[chicol, anchor=north east, inner sep=1pt] at ($(target)+(208:1.04)$) {$\chi_{i,r,m}$};

\end{tikzpicture}
    \caption{An example of 3D-bistatic Doppler profile geometry.}
    \label{fig:3}
\end{figure}

By accounting for the angle of departure (AoD) from the tAP and the angle of arrival (AoA) at the rAP, we extend the standard bistatic Doppler expression \cite{willis2005bistatic} to a 3D model. Let $\bp(t)\in\mathbb{R}^3$ and ${\mathbf v}(t)=d\bp(t)/dt$ denote the position and velocity vectors, respectively, of a target located in the $i$-th radar cell at time $t$. Furthermore, the fixed position of the $m$-th AP is denoted by $\bq_m \in \mathbb{R}^3$. 
As depicted in Fig.~\ref{fig:3}, the target--AP distance vector can be written as $\bd_{i,m}(t) = \bp(t) - \bq_m=d_{i,m}(t){\mathbf u}_{i,m}(t)$, where $d_{i,m}(t) = \|{\bd_{i,m}(t)}\|$ and the corresponding unit vector defined as ${\mathbf u}_{i,m}(t)=[\sin\theta_{i,m}(t)\cos\varphi_{i,m}(t), \sin\theta_{i,m}(t)\sin\varphi_{i,m}(t), \cos\theta_{i,m}(t)]^{\rm T}$, with $\theta_{i,m}(t)$ and $\varphi_{i,m}(t)$ denote the zenith and azimuth AoA/AoD. For the path tAP ($m$) $\!\rightarrow\!$ radar cell ($i$) $\!\rightarrow\!$ rAP ($r$), the bistatic path length and the associated bistatic delay are
\begin{equation}
d_{i,r,m}(t)=d_{i,m}(t)+d_{i,r}(t),\quad
\tau_{i,r,m}(t)={d_{i,r,m}(t)}/{c},
\label{eq:bistatic_delay}
\end{equation}
where $c$ is the speed of light. The corresponding bistatic Doppler shift is then given by
\begin{equation}
\begin{aligned}
f_{i,r,m}^d(t)&=-\frac{1}{\lambda}\frac{dd_{i,r,m}(t)}{dt}
=-\frac{{\mathbf v}^{\rm T}(t)\big[{\mathbf u}_{i,m}(t)+{\mathbf u}_{i,r}(t)\big]}{\lambda},
\end{aligned}
\label{eq:Doppler1}
\end{equation}
where $\lambda=c/f_c$, with $f_c$ the carrier frequency.
The instantaneous 3D bistatic Doppler shift can be written as
\begin{equation}
    f_{i,r,m}^d(t)=-\frac{2v(t)f_c}{c}
    \cos\!\left(\frac{\psi_{i,r,m}(t)}{2}\right)
    \cos\!\left(\chi_{i,r,m}(t)\right),
    \label{eq:3Ddoppler}
\end{equation}
with $v(t)=\|{\mathbf v(t)}\|$. The angles $\psi_{i,r,m}(t)$ and $\chi_{i,r,m}(t)$ are given by 
\begin{align*}
\psi_{i,r,m}(t)
&=
\arccos\!\left(
{{\bd}_{i,m}^{\,T}(t){\bd}_{i,r}(t)}/
{\|{\bd}_{i,m}(t)\|\,\|{\bd}_{i,r}(t)\|}
\right),\\
\chi_{i,r,m}(t)
&=
\arccos\!\left(
{{\mathbf v}^{\,T}(t){\mathbf b}_{i,r,m}(t)}/{v(t)}
\right),
\\
{\mathbf b}_{i,r,m}(t)
&=
{\big({\mathbf u}_{i,m}(t)+{\mathbf u}_{i,r}(t)\big)}/
{\|{\mathbf u}_{i,m}(t)+{\mathbf u}_{i,r}(t)\|}.
\end{align*}
where $\chi_{i,r,m}(t)$ is defined for $v(t)>0$; for $v(t)=0$, the Doppler shift in \eqref{eq:Doppler1} is simply $f^d_{i,r,m}(t)=0$.
Throughout this work, the target is assumed to move with a constant velocity $\mathbf{v}$ over a processing block, i.e., $\mathbf{p}(t)=\mathbf{p}_0+(t-t_0)\mathbf{v}$. Because the target displacement over the $N_s$ sensing symbols is negligible compared to the AP-target distances, the geometric parameters (${\mathbf u}_{i,m}$, $d_{i,m}$, $\tau_{i,r,m}$) and Doppler shifts $f^d_{i,r,m}$ remain approximately invariant across these symbols and are evaluated at the reference time $t_0$.

\subsection{Propagation Channels}\label{sec:2.2}
We then discuss three different propagation channels required for the ISAC framework. Given the airborne geometry of the target, the sensing link is dominated by the line-of-sight (LoS) component; hence, we consider only the LoS path in the sensing channel model. For both the AP–AP and the UE–AP links, we adopt a Rician fading model with a random phase shift \cite{chu2023integrated,ozdogan2019performance}. 
\subsubsection{Sensing channel}
\label{subsubsec:sensing_channel} We assume the target is in the $i$-th radar cell, where its displacement introduces dynamic channel fluctuations through Doppler phase shifts and multipath reflections. Over a single OFDM symbol, the link between the tAP ($m$) and the rAP ($r$) is therefore modeled as a linear time‑varying (LTV) channel, given by
\begin{equation}
   \boldsymbol{{\calH}}_{i,r,m}(t,\tau) =  \tilde{\alpha}_{i,r,m}\, \bA_{i,r,m}\, e^{j2\pi f^d_{i,r,m} t} \delta(\tau - \tau_{i,r,m}),
   \label{eq:LTV}
\end{equation}
where $\tilde{\alpha}_{i,r,m} = \sqrt{\beta_{i,r,m}}\alpha_{i,r,m}$ is the complex gain of the propagation path, which encapsulates both the round‑trip large‑scale fading (LSF) and the target's RCS at $\bp_i$. $\bA_{i,r,m}=\ba_r\left(\varphi_{r,\bp_i},\theta_{r,\bp_i}\right) \ba_{m}^{\rm H}\left(\varphi_{m,\bp_i},\theta_{m,\bp_i}\right)$ denotes the steering matrix, with $\ba_m(\varphi,\theta) \in \mathbb{C}^{N_a \times 1}$ representing the steering vector corresponding to azimuth $\varphi$ and zenith $\theta$ for an arbitrary array geometry, which is left unspecified until the simulation stage to keep the formulation general. In \eqref{eq:LTV}, $\tau_{i,r,m}\triangleq\tau_{i,r,m}(t_0)$ denotes the propagation delay associated with the bistatic path defined in \eqref{eq:bistatic_delay}. Taking the Fourier transform of \eqref{eq:LTV} with respect to $\tau$ yields the time–frequency channel, 
\begin{equation}
\begin{aligned}
     \bar\bH_{i,r,m}(t,f)&=\int _{-\infty}^{+ \infty} \boldsymbol{{\calH}}_{i,r,m}(t,\tau) e^{-j2 \pi f \tau} d\tau \quad \\
     &= \tilde{\alpha}_{i,r,m}\, \bA_{i,r,m}\, e^{j2\pi f^d_{i,r,m} t} e^{-j2{\pi}f\tau_{i,r,m}}
\end{aligned}
    \label{eq:channel_f_domain}
\end{equation}
The channel $\bar\bH_{i,r,m}(t,f)$ is then sampled once per OFDM symbol, at $t = n' T_s$, where $n' \in \{0,1,\dots,N_s-1\}$ is the OFDM symbol index. After CP removal, only the useful portion of each received symbol contributes to the frequency-domain processing. Evaluating \eqref{eq:channel_f_domain} at the discrete subcarrier frequencies $f=n/T$ with $n \in \{0, \ldots, N_c - 1\}$, gives the per‑subcarrier, per‑symbol sensing channel
\begin{equation}
\bH_{i,r,m}(n,n')= 
\tilde{\alpha}_{i,r,m} \bA_{i,r,m} \xi_{i,r,m}(n) \omega_{i,r,m}(n'),
\label{eq:sensing_Channel}
\end{equation} 
where delay phase rotation across subcarriers and Doppler phase evolution across OFDM symbols are defined as $\xi_{i,r,m}(n) = e^{-j2\pi n \tau_{i,r,m}/T}$ and $\omega_{i,r,m}(n')=e^{j2\pi n' f_{i,r,m}^d T_s}$, respectively.
Following the Swerling‑I model, $\alpha_{i,r,m}$ remains constant across all OFDM symbols within a processing block \cite{behdad2022power}, provided $T_s N_s \ll T_c$.
\subsubsection{Direct-AP channel}
\label{subsubsec:direct_channel} In the multistatic architecture, the direct channel between a tAP $m$ and an rAP $r$ consists of a deterministic LoS component and a collection of NLoS components generated by environmental scatterers. Since the AP positions are fixed and known, the static LoS path can be accurately estimated beforehand and canceled at the CPU. In contrast, the NLoS components, arising from unmodeled quasi-static scatterers, remain as unknown environmental clutter to rAPs and must be inferred from received OFDM symbols \cite{liesegang2025scalable,behdad2024multi}. Moreover, we assume the clutter channel is frequency-flat over each subcarrier $n$ and constant over the $N_s$ sensing symbols, but varies across subcarriers. We express the narrowband channel on subcarrier $n$ as
\begin{equation}
    \bG_{r,m}(n) = \varkappa_{r,m}^{\text{AP}}\left(\bar{\bG}_{r,m}(n) + \ell_{r,m}(n)\bV_{r,m} \right)
    \label{eq:APchannel}
\end{equation}
where \mbox{$\varkappa_{r,m}^{\text{AP}} = \sqrt{\beta_{r,m}^{\text{AP}}/(1 + K_{r,m}^{\text{AP}})}$} collects the LSF and the Rician K-factor; \mbox{$\bar{\bG}_{r,m}(n) \in \bbC^{N_a\times N_a}$} contains the correlated NLoS/clutter components, with
\begin{equation}
        \bar{\bg}_{r,m}(n) = {\rm vec}(\bar{\bG}_{r,m}(n)) \sim \calCN(\bzero_{N_a^2},\bQ_{r,m}(n)),
        \label{eq:clutter}
\end{equation}
where $\bQ_{r,m}(n)\in\mathbb{C}^{N_a^2\times N_a^2}$ denotes the clutter spatial covariance matrix on subcarrier $n$, and the clutter channels are
assumed independent across subcarriers.
The clutter spatial covariance matrix is handled differently according to the specific clutter model assumed during sensing processing (Section~\ref{sec:5}).

Moreover, $\ell_{r,m}(n) = \sqrt{K_{r,m}^{\text{AP}}}e^{j \psi_{r,m}^{\text{AP}}(n)}$ is the complex LoS gain with random phase  \mbox{$\psi_{r,m}^{\text{AP}}\sim \calU[0,2\pi]$}, and $\bV_{r,m} = \ba_r\left(\varphi_{r,m},\theta_{r,m}\right) \ba_{m}^{\rm H}\left(\varphi_{m,r},\theta_{m,r}\right) \in \bbC^{N_a \times N_a}$ is the deterministic array response associated with the LoS direction.
The Rician K-factor is parameterized using the LoS probability model according to \cite{dandrea2020uav}
\begin{equation*}
    K_{r,m}^{\text{AP}} = {p_{\rm LoS}(d_{r,m})}/\big({1-p_{\rm LoS}(d_{r,m})\big)}
\end{equation*}
where $p_{\rm LoS}(d_{r,m})$ is the LoS probability that depends on the inter‑AP distance $d_{r,m}$ between APs $r$ and $m$ \cite[Table 7.2-1]{3gpp36873}. 

\subsubsection{Communication channel}
\label{subsubsec:comm_channel}The uplink channel from UE $k$ to tAP $m$ is modeled analogously using an $N_a$-dimensional Rician fading process \cite{ozdogan2019performance,chu2023integrated},
\begin{equation}
    \bh_{k,m}(n) = \varkappa_{k,m}^{\text{UE}}\left( \sqrt{K_{k,m}^{\text{UE}}} e^{j \psi_{k,m}^{\text{UE}}(n)} \ba_{k,m} + \bh_{k,m}^{\text{SC}}(n) \right)
    \label{eq:comm_channel}
\end{equation}
where $\varkappa_{k,m}^{\text{UE}}=\sqrt{{\beta_{k,m}^{\text{UE}}}/\big({K_{k,m}^{\text{UE}} + 1}\big)}$, with $K_{k,m}^{\text{UE}}$ is the Rician K-factor and $\beta_{k,m}^{\text{UE}}$ is the LSF coefficient, $\psi_{k,m}^{\text{UE}}(n) \sim \calU[0,2\pi]$ models the LoS phase drift, $\ba_{k,m}$ is the steering vector at the tAP $m$, and $\bh_{k,m}^{\text{SC}}(n) \sim \mathcal{CN}(\mathbf{0}_{N_a}, \mathbf{C}_{N_a})$ captures diffuse multipath. 

\subsection{UL Training and Channel Estimation} \label{subsec:2.3}
During uplink training, each UE transmits pilot symbols over $N_{tr}$ OFDM symbols ($N_{tr} <N_{s,\rm total} \ll N_{\rm coher}$). Following the rationale in \cite{chu2023integrated} to reduce pilot overhead, subcarriers are grouped into $\Delta = N_c/N_{c,\Delta}$ blocks of $N_{c,\Delta}$ consecutive subcarriers over which fast fading is assumed constant. Therefore, pilot symbols are inserted at subcarrier indices $n \in \{\delta_n N_{c,\Delta} \}_{\delta_n =0}^{\Delta-1}$ and training symbol indices $n' = 0,\dots,N_{tr}-1$. Let $\Phi_k(\delta_n, n')$ denote the pilot symbol of UE $k$ on the $\delta_n$-th block and $n'$-th symbol, normalized such that $\sum_{\delta_n=0}^{\Delta-1}\sum_{n'=0}^{N_{\mathrm{tr}}-1}|\Phi_k(\delta_n, n')|^2 = N_{\mathrm{tr}}\Delta$. Pilot sequences are mutually orthogonal across groups and reused among UEs in $\mathcal{T}_k$, i.e., the set of UEs that share the same pilot as UE $k$.
During the training phase, free of sensing interference as APs are silent, the pilot observation received at AP $m$ is
\begin{equation}
   \bar{\by}_{m}(n,n')=\sum\nolimits_{k=1}^{K} \sqrt{P_k}\,\Phi_{k}(n,n')\, \bh_{k,m}(n)+\bar{\bz}_{m}(n,n'),
   \label{eq:pilot-received signal}
\end{equation}
where $P_k$ is the UL transmit power of UE $k$, and $\bar{\bz}_{m} \sim\mathcal{CN}(\bm0,\sigma_{z,m}^2\bI_{N_a})$ is additive white Gaussian noise (AWGN). Correlating $\bar{\by}_{m}(n,n')$ with UE $k$'s pilot sequence yields the matched-filter observation,
\begin{equation}
\begin{aligned}
     \tilde{\by}_{m}(n)&= \frac{1}{\sqrt{N_{tr}}}  \sum\nolimits_{n'=0}^{N_{tr}-1} \Phi_{k}^*(n, n')\, \bar{\by}_{m}(n,n'),\\
     &=\sum\nolimits_{k' \in \mathcal{T}_{k}} \sqrt{N
    _{tr} P_{k'}}\, \bh_{k',m}(n )+ \tilde{\bz}_{m}(n)
\end{aligned}
 \label{eq:corelation-with-observation}
\end{equation}
where $\tilde{\bz}_{m}(n)$ is the effective noise. Assuming the large-scale parameters ($\beta_{k,m}^{\text{UE}}$, $K_{k,m}^{\text{UE}}$, $\bC_{N_a}$, and $\ba_{k,m}$) are known or perfectly estimated, we apply a vector linear minimum mean-square estimator (V‑LMMSE) for channel estimation~\footnote{Note that the channel $\bh_{k,m}(n)$ will be estimated every $n=\delta_n N_{c,\Delta}$, where $\delta_n=\{0, \dots, \Delta-1\}$.}. Various estimation strategies have been studied in \cite{buzzi2017user,ozdogan2019performance}. The channel covariance at AP $m$ can be calculated as
\begin{equation*}
    \bC_{\bh_{k,m}}= (\varkappa_{k,m}^{\text{UE}})^2 \left(K_{k,m}^{\text{UE}}\, \ba_{k,m} \ba_{k,m}^H +\bC_{N_a}\right),
\end{equation*}
and the received observation covariance is 
\begin{equation*}
    \bC_{\tilde{\by}_{m}}= \sum\nolimits_{k' \in \mathcal{T}_{k}} N_{tr} P_{k'}\, \bC_{\bh_{k',m}} + \sigma_{z,m}^2 \bI_{N_a}.
\end{equation*}
Following \cite{buzzi2017cell}, we omit the step-by-step derivation of the estimated channel and directly present the resulting V‑LMMSE estimate of $\bh_{k,m}(n)$ as
\begin{equation}
    {\hat{\bh}}_{k,m}(n)= \sqrt{N_{tr} P_{k}}\, \bC_{\bh_{k,m}}\,   \bC_{\tilde{\by}_{m}}^{-1}\, \tilde{\by}_{m}(n).
    \label{eq:Channel-Estimation}
\end{equation}

\subsection{Transmission Signal} \label{subsec:2.4}
In DL, each tAP transmits a dual-purpose C\&S OFDM signal. We denote by $x_k(n,n')$ the unit-power communication data symbol intended for UE $k$ on OFDM resource element (RE) ($n,n'$), drawn from a conventional modulation and coding scheme. Analogously, $x_{i,m}(n,n')$ denotes the unit-power sensing symbol transmitted by tAP $m$ on the same RE, dedicated to illuminating the candidate target position $\bp_i$. 
For the communication part, we consider maximum‑ratio transmission (MRT)~\cite{demir2021foundations} precoding given by 
\begin{equation}
    \bw_{k,m} =\hat{\bh}_{k,m}^*/\bigl(\sqrt{{\mathbb{E}[\|\hat{\bh}_{k,m}\|^2]}}\bigr).
   \label{eq:precoder-normal}
\end{equation}
This choice is motivated by the low complexity and scalability of MRT, which
can be computed locally at each tAP from its own channel estimates; more
advanced precoding schemes are left for future work. For the sensing part, since the position of the inspected radar cell is known, the beamformer is chosen as the steering vector and is given by
\begin{equation}
       \bw_{0,m}(\bp_i) = \ba_{m}(\varphi_{m,\bp_i}, \theta_{m,\bp_i})/\|\ba_{m}(\varphi_{m,\bp_i}, \theta_{m,\bp_i})\|.
   \label{eq:precoder-sensing}
\end{equation}

Moreover, to allocate the transmit power between the C\&S, we adopt the generalized fractional power allocation (GFPA) strategy proposed in \cite{liesegang2025scalable}. To govern the allocation policy, we introduce the design exponents ${\kappa_c},{\kappa_s} \in [-1,1]$, which allow the network to favor stronger links (${\kappa} >0$), enforce uniform allocation ($\kappa = 0$), or prioritize weaker links ($\kappa < 0$) \cite{liesegang2025scalable}. 
To avoid large disparities between the C\&S power coefficients under different allocation policies, we define the normalization factors $c_m = 1 / \max_k (\beta_{k,m}^{\rm UE})^{\kappa_c}$ and $s_m = 1 / \max_i (\beta_{i,m}^{\rm tx})^{\kappa_s}$, where $\beta_{i,m}^{\rm tx}$ denotes the LSF coefficient from tAP $m$ to the center of the inspected radar cell $i$ ($\bp_i$). For UE $k$ and radar cell $i$, the resulting power coefficients at tAP $m$ are given by $\mu_{k,m} = p_m c_m (\beta_{k,m}^{\rm UE})^{\kappa_c}$ and $\eta_{i,m} = p_m s_m (\beta_{i,m}^{\rm tx})^{\kappa_s}$, where the scaling factor $p_m$ is chosen to satisfy the maximum power budget $P_m$ per tAP,
\begin{equation}
    p_m=
    \frac{P_m}
    {c_m\sum_{k\in\mathcal K_m}(\beta_{k,m}^{\rm UE})^{\kappa_c}
    +
    s_m\sum_{i\in\mathcal S_m}(\beta_{i,m}^{\rm tx})^{\kappa_s}}.
    \label{eq:FPC}
\end{equation}

According to the above definitions, the transmitted signal from tAP $m$ on one OFDM RE is
\begin{equation}
\begin{aligned}
      \mathbf{s}_{m}(n,n')&=\sum\nolimits_{k \in {\cal{K}}_{m}}  \sqrt{\mu_{k,{m}}} \bw_{k,m} x_k(n,n') \\  &\quad
      + \sum\nolimits_{i \in {\cal S}_{m}} \sqrt{\eta_{i,{m}}} \bw_{0,{m}}(\bp_{i}) x_{i,m}(n,n').   
\end{aligned}
\label{eq:s_m}
\end{equation}

\section{Achievable Data Rate} \label{sec:3}
In this section, we formulate a lower bound on the achievable DL data rate for UE $k$ using the so-called use-and-then-forget (UatF) bound \cite{demir2021foundations}. Here, the APs design their precoders based on channel estimates, while the UE relies solely on channel distribution information (CDI) rather than instantaneous channel realizations \cite{bjornson2017massive,interdonato2016performance}.
\subsection{DL received signal model}
The received signal at UE $k$ on one OFDM RE is
\begin{equation}
    y_k(n,n') = \sum\nolimits_{m \in \calM^\text{tx}} \bh^{\rm T}_{k,m}(n) \bs_m(n,n') + z_k(n,n'),
    \label{eq:yk_basic_UatF}
\end{equation}
where $z_k(n,n') \sim \mathcal{CN}(0,\sigma_k^2)$ is the UE's receiver noise. For notational compactness, we omit the explicit $(n,n')$ dependence in what follows. Substituting the transmitted signal \eqref{eq:s_m} and separating desired, interference, and noise contributions, \eqref{eq:yk_basic_UatF} can be written as
\begin{equation}
    y_k = \mathcal{A}_k + \mathcal{B}_k + \mathcal{C}_k + \mathcal{D}_k + z_k,
    \label{eq:yk_compact_UatF}
\end{equation}
where, decomposing the effective DL channel gain $G_k \triangleq \sum_{m \in \calM_{k}^{\rm tx}} \sqrt{\mu_{k,m}}\, \bh^{\rm T}_{k,m} \bw_{k,m}$ into its mean $\mathbb{E}[G_k]$ and the zero-mean beamforming gain uncertainty $G_k-\mathbb{E}[G_k]$~\cite[Theorem~5.2]{demir2021foundations},
\begin{align}
    \mathcal{A}_k &\triangleq \mathbb{E}[G_k]\, x_k, \qquad
    \mathcal{B}_k \triangleq \big(G_k - \mathbb{E}[G_k]\big)\, x_k, \\
    \mathcal{C}_k &\triangleq \sum\nolimits_{k' \neq k}\sum\nolimits_{m \in \calM_{k'}^{\rm tx}}
    \sqrt{\mu_{k',m}}\, \bh^{\rm T}_{k,m} \bw_{k',m}\, x_{k'}, \\
    \mathcal{D}_k &\triangleq \sum\nolimits_{m\in\calM^{\rm tx}}\sum\nolimits_{i \in \calS_m}
    \sqrt{\eta_{i,m}}\, \bh^{\rm T}_{k,m} \bw_{i,m}\, x_{i,m},
\end{align}
denote the desired signal over the average channel, the beamforming gain uncertainty, the multiuser interference, and the sensing interference, respectively. Here, $\bw_{i,m}=\bw_{0,m}(\bp_i)$ for notational simplicity. 
\subsection{UatF SINR expression}
Assuming all data and sensing symbols are independent, zero-mean, unit-variance, and independent of the noise and channel realizations, the lower bound for the data rate is then defined as 
\begin{equation}
\begin{aligned}
      R_k = \big({N_{dl}}/{N_{\rm coher}}\big) \big({T}/{T_s}\big) B\log_2(1+\gamma_k^{\text{UatF}}),
\end{aligned}
\label{eq:data_rate}
\end{equation}
where the factor $N_{\rm dl}/N_{\rm coher}=(N_{\rm coher}-N_{tr})/N_{\rm coher}$ accounts for the training overhead, assuming that the ISAC signal in \eqref{eq:s_m} is transmitted throughout the DL phase of the coherence interval, of which $N_s$ symbols are processed for sensing, while $T/T_s$ represents the CP efficiency. The communication SINR $\gamma_k^{\text{UatF}}$ is defined as 
\begin{equation}
    \gamma_k^{\rm UatF} = \frac{|\mathbb{E}[G_k]|^2}
    {\mathbb{E}[|\mathcal{B}_k|^2] + \mathbb{E}[|\mathcal{C}_k|^2] + \mathbb{E}[|\mathcal{D}_k|^2] + \sigma_k^2}.
     \label{eq:UatF_SINR_parameters}
\end{equation}
The expectation terms in \eqref{eq:UatF_SINR_parameters} depend on the channel statistics and the adopted precoding scheme. Under the considered Rician fading model with random phase shifts, these expectations do not generally admit tractable closed-form expressions. In particular, the closed-form expressions available for the special case of Rayleigh fading (corresponding to a Rician $K$-factor of zero) cannot be directly extended to the general Rician case. Therefore, the expectation terms are evaluated numerically using Monte Carlo simulations. Specifically, $10^3$ independent channel realizations are generated, and the corresponding sample averages are used to approximate the required expectations. The resulting estimates are then substituted into \eqref{eq:UatF_SINR_parameters} to evaluate the SINR and the achievable DL data rate.
\section{Joint Detection and Estimation Framework} \label{sec:4}
In general, ISAC systems can be categorized into two primary operational paradigms, namely network-level and link-level ISAC, each evaluated using distinct performance metrics \cite{meng2024cooperative}. For the sensing function, the literature commonly relies on three fundamental figures of merit: sensing SNR, probability of detection ($P_d$), and sensing mutual information (MI) \cite{choi2024joint,wei2023waveform}. Since this work focuses primarily on link-level design and receiver-side signal processing, we adopt the sensing SCNR as our primary performance metric. The sensing SCNR accounts for the combined effects of 
target echo, environmental clutter, and thermal noise, 
and provides a useful indicator of detection performance 
\cite{liesegang2025scalable}. However, the relationship 
between SCNR and $P_d$ also depends on the detection 
statistic and the dimension of the target subspace. 
For this reason, we complement the SCNR analysis with 
a direct evaluation of $P_d$.

Practical ISAC environments feature unpredictable scatterers that corrupt received echoes with spatially varying clutter. While CF-mMIMO provides rich spatial diversity to boost target observability, fully exploiting these spatial DoFs requires realistic clutter modeling. Therefore, two clutter models are considered in what follows to capture different practical operating conditions.

In the multistatic CF-ISAC network considered, each tAP-rAP pair observes a distinct bistatic Doppler frequency determined by its spatial geometry (Fig.~\ref{fig:3}). However, these Doppler frequencies are coupled through the common target position $\mathbf{p}$ and velocity vector $\mathbf{v}$. To model intra-cell position uncertainty, the target position within the $i$-th radar cell is expressed as $\bp = \bp_i + \Delta \bp$, where $\bp_i$ denotes the known cell center and $\Delta \bp$ represents an unknown position offset bounded by system parameters such as the total bandwidth.

To preserve spatial geometry and avoid high-dimensional estimation of per-pair Doppler shifts, we directly estimate the target's physical state ($\Delta \bp$ and $\mathbf{v}$). Unlike our preliminary work \cite{darabi2026joint}, which assumed clutter-free conditions and zero offset, the unknown parameter vector, under the target-present hypothesis, is defined as $\bm{\eta} = \{\Delta \bp, \mathbf{v}, \bm{\alpha}_{i,r}, \bar{\bg}_{r,m}\}$, which collects the position offset, velocity, target reflectivity, and clutter channel vectors. Hence, we propose PSO-aided GLRT detectors to solve the binary hypothesis test and estimation problem under both clutter models. The detailed processing steps and models are presented in the subsequent sections.

\section{GLRT-Based Detector Design} \label{sec:5}
This section develops the proposed GLRT detector for the two clutter models considered. First, we present the received-signal model and formulate the binary hypothesis test; then we derive the GLRT and evaluate the resulting sensing SCNR for each scenario. 
Following the UTC approach in \cite{liesegang2025scalable}, we perform $S$ disjoint binary hypothesis tests, one per inspected cell. Hence, in the $i$-th test, only the observations of the rAPs $r \in\mathcal{M}^{\rm rx}_{\mathbf{p}_i}$ are used, and the echoes from the other inspected cells $\mathbf{p}_{i'}$, $i'\neq i$, are neglected at the detector design stage. Hereafter, we focus on the $i$-th test, inspecting the corresponding radar cell centered at $\bp_i$. Let $b_i \in \{0,1\}$ denote a binary indicator variable that equals $1$ if the $i$-th radar cell is occupied by the target and $0$ otherwise. The $N_a$-dimensional received signal at rAP $r$ over the $(n,n')$-th OFDM RE is
\begin{equation}
    \begin{aligned}
   {\by}_r(n,n') = \sum\nolimits_{i=1}^{S} b_i \sum\nolimits_{m \in \calM^{\rm tx}}  \bH_{i,r,m}(n,n') \bs_{m}(n,n')\\
    + \sum\nolimits_{m \in \calM^{\rm tx}} {\bG}_{r,m}(n) \bs_{m}(n,n') +{\bz}_r(n,n'),
    \end{aligned}
    \label{eq:sensing-received-signal1}
\end{equation}
with ${\bz}_r\sim\mathcal{CN}(\bm 0,\sigma_z^2\bI_{N_a})$ denotes the AWGN at rAP $r$. Since a single target is assumed throughout this work, at most only one radar cell is occupied at any given time, i.e., $\sum_{i=1}^{S} b_i\leq1$. Following the CF literature \cite{liesegang2025scalable,mao2024communication,behdad2024multi}, we assume that the transmitted signal is known at rAPs, as all APs are coordinated via a single CPU. Moreover, we assume that only the LoS part of the ${\bG}_{r,m}(n)$ in \eqref{eq:APchannel} is perfectly estimated for all $(r,m) \in {\calM^{\rm rx} \times \calM^{\rm tx}}$ pairs \cite{behdad2024multi} and thus removed before sensing processing. For notational convenience, based on \eqref{eq:sensing_Channel} and \eqref{eq:s_m} we define target's spatial signature matrix, denoted by $\bD_{i,r}= \mathrm{mat}\left( \left\{ \bd_{i,r,m}(n,n') \right\}_{m \in \mathcal{M}^{\mathrm{tx}}} \right) \in \mathbb{C}^{N_a \times \left\vert\calM^{\rm tx}\right\vert}$ with $\bd_{i,r,m}= \sqrt{\beta_{i,r,m}} \bA_{i,r,m} \bs_{m} \xi_{i,r,m}\omega_{i,r,m}$ defined per OFDM RE and the corresponding target response vector is then $\bm{\alpha}_{i,r}=\left[\alpha_{i,r,1},\ldots, \alpha_{i,r,\left\vert\calM^{\rm tx}\right\vert}\right]^{\rm T} \in \mathbb{C}^{\left\vert\calM^{\rm tx}\right\vert}$. After LoS cancellation, \eqref{eq:sensing-received-signal1} can be written for one $(n,n')$ RE as
\begin{equation}
    \begin{aligned}
   \bar{\by}_r \approx b_i \bD_{i,r} \bm{\alpha}_{i,r}
   +\sum\nolimits_{m \in \calM^{\rm tx}} \varkappa_{r,m}^{\rm AP}\bar{\bG}_{r,m} \bs_{m} + \bar{\bz}_r.
    \end{aligned}
    \label{eq:sensing-received-signal2}
\end{equation}
\subsection{Clutter As Additional Noise (CAN)} \label{sec:5.1}
In the CAN model, we assume prior knowledge of $\bar{\bG}_{r,m}$ in \eqref{eq:sensing-received-signal2} through its spatial covariance matrix as defined in \eqref{eq:clutter}. 
Following the identity ${\rm vec}(\bX \bY \bZ) = (\bZ^{\rm T} \otimes \bX){\rm vec}(\bY)$ stated in \cite[(520)]{petersen2012matrix}, and recalling that $\bar{\bg}_{r,m}(n)$ is constant over the $N_s$ OFDM symbols, stacking
\eqref{eq:sensing-received-signal2} over $n'$ yields
\begin{equation}
    \tilde{\by}_r(n)\approx b_i\tilde{\bD}_{i,r}(n)\bm{\alpha}_{i,r}+\tilde{\bg}_r(n)+\tilde{\bz}_r(n),
    \label{eq:stack1}
\end{equation}
where $\tilde{\by}_r(n)=[\bar{\by}_r^{\rm T}(n,0),\dots,\bar{\by}_r^{\rm T}(n,N_s-1)]^{\rm T}\in\bbC^{N_aN_s}$,
$\tilde{\bD}_{i,r}(n)$ and $\tilde{\bz}_r(n)$ are defined similarly, and
\begin{equation}
    \tilde{\bg}_r(n)=\sum\nolimits_{m\in\calM^{\rm tx}}\varkappa_{r,m}^{\rm AP}
    \bS_m(n)\bar{\bg}_{r,m}(n),
\end{equation}
with $\bS_m(n)=\bX_m^{\rm T}(n)\otimes\bI_{N_a}$ and
$\bX_m(n)=[\bs_m(n,0),\dots,\bs_m(n,N_s-1)]\in\bbC^{N_a\times N_s}$.
From \eqref{eq:clutter}, and assuming independent clutter channels across
tAPs, $\tilde{\bg}_r(n)\sim\calCN(\bzero,\tilde{\bQ}_r(n))$ with
\begin{equation}
    \tilde{\bQ}_r(n)=\sum\nolimits_{m\in\calM^{\rm tx}}(\varkappa_{r,m}^{\rm AP})^2
    \bS_m(n)\bQ_{r,m}(n)\bS_m^{\rm H}(n).
\end{equation}
Finally, stacking \eqref{eq:stack1} over all $N_c$ subcarriers, we obtain $N=N_aN_cN_s$ samples per rAP, collected in $\ddot{\by}_{i,r} = [\tilde{\by}_r^{\rm T}(0),\dots,\tilde{\by}_r^{\rm T}(N_c-1)]^{\rm T}\in\bbC^{N}$, with $\ddot{\bD}_{i,r}\in\bbC^{N\times|\calM^{\rm tx}|}$, $\ddot{\bg}_r$, and $\ddot{\bz}_r$ defined similarly. Since the clutter is independent across subcarriers, its covariance is block-diagonal,
\begin{equation}
    \ddot{\bQ}_r = {\rm blkdiag}\left(\tilde{\bQ}_r(0),\dots,\tilde{\bQ}_r(N_c-1)\right)\in\bbC^{N\times N}.
\end{equation}
Accordingly, the hypothesis test for the $i$-th radar cell is 
\begin{equation}
    \left\{\begin{array}{ll}
        H_1: & \ddot{\by}_{i,r} = \ds \ddot{\bD}_{i,r} \bm{\alpha}_{i,r}  + \ddot{\bg}_r + \ddot{\bz}_r \\
        H_0: & \ddot{\by}_{i,r} = \ds \ddot{\bg}_r + \ddot{\bz}_r.
    \end{array} \right.
    \label{eq:hypothesis_CAN}
\end{equation}
Assuming that the aggregate clutter $\ddot{\bg}_r$ and thermal noise $\ddot{\bz}_r$ are mutually independent complex Gaussian processes, the total disturbance under both hypotheses is distributed as $\ddot{\bg}_r+\ddot{\bz}_r \sim \mathcal{CN}(\bm{0},\bm{\Psi}_r)$ with $\bm{\Psi}_r= \ddot{\bQ}_r+\sigma_z^2\bI_N$.
From \eqref{eq:hypothesis_CAN}, the observations under $H_1$ depend on the unknown parameters $\bm{\eta}^{\rm CAN}=\{\Delta\bp,\mathbf{v},\bm{\alpha}_{i,r}\}$. To avoid tailoring the detector to a specific statistical model of the target reflectivity, we treat $\bm{\alpha}_{i,r}$ as an unknown deterministic parameter~\cite{liesegang2025scalable}. Assuming independent disturbances across rAPs, the GLRT maximizes the likelihood over $\bm{\alpha}_{i,r}$ separately at each rAP and over the common target state jointly across all rAPs, i.e.,
\begin{equation}
\frac{\underset{\Delta\bp,\mathbf v}{\max}\;
\prod_{r\in\calM^{\rm rx}_{\bp_i}}\underset{\bm\alpha_{i,r}}{\max}\,
f\big(\ddot{\by}_{i,r}\,|\,H_1,\bm{\eta}^{\rm CAN}\big)}
{\prod_{r\in\calM^{\rm rx}_{\bp_i}}
f\big(\ddot{\by}_{i,r}\,|\,H_0\big)}
\test\delta_{i,\rm CAN},
\label{eq:GLRT-CAN1}
\end{equation}
where $\delta_{i,\rm CAN}$ is the suitable decision threshold. Since the aggregate clutter-plus-noise term is complex Gaussian, the PDFs of the
observation at rAP $r$ under $H_1$ and $H_0$ are
\begin{align}
f\big(\ddot{\by}_{i,r}\,|\,H_1,\bm{\eta}^{\rm CAN}\big)
&=\frac{e^{-(\ddot{\by}_{i,r}-\ddot{\bD}_{i,r}\bm\alpha_{i,r})^{\rm H}
\bm\Psi_r^{-1}(\ddot{\by}_{i,r}-\ddot{\bD}_{i,r}\bm\alpha_{i,r})}}
{\pi^N\det(\bm\Psi_r)},\\
f\big(\ddot{\by}_{i,r}\,|\,H_0\big)
&=\frac{e^{-\ddot{\by}_{i,r}^{\rm H}\bm\Psi_r^{-1}\ddot{\by}_{i,r}}}
{\pi^N\det(\bm\Psi_r)},
\end{align}
where $\ddot{\bD}_{i,r}$ depends on $(\Delta\bp,\mathbf v)$. Substituting the PDFs back into \eqref{eq:GLRT-CAN1} and taking the logarithm yields a closed-form statistic, as shown in \eqref{eq:GLRT-CAN2} at the top of the next page.
\begin{figure*}[t]
\begin{equation}     
\max_{\Delta\bp,\mathbf v}\sum\nolimits_{r\in\calM^{\rm rx}_{\bp_i}}
\max_{\bm{\alpha}_{i,r}}\Big[2\Re\big\{\bm{\alpha}_{i,r}^{\rm H}\ddot{\bD}_{i,r}^{\rm H}
\bm{\Psi}_r^{-1}\ddot{\by}_{i,r}\big\}
-\bm{\alpha}_{i,r}^{\rm H}\ddot{\bD}_{i,r}^{\rm H}\bm{\Psi}_r^{-1}\ddot{\bD}_{i,r}\bm{\alpha}_{i,r}\Big]
\test\ln\delta_{i,\rm CAN} .\label{eq:GLRT-CAN2} 
\end{equation}
\vspace{-2mm}
\hrule
\end{figure*}
Under $H1$, for a fixed $(\Delta\bp,\mathbf v)$, the MLE of $\bm{\alpha}_{i,r}$ can be derived from \eqref{eq:GLRT-CAN2} as
\begin{equation}
\hat{\bm{\alpha}}_{i,r}=\left(\ddot{\bD}_{i,r}^{\rm H}  \bm{\Psi}_r^{-1} \ddot{\bD}_{i,r} \right)^{-1} \ddot{\bD}_{i,r}^{\rm H} \bm{\Psi}_r^{-1} \ddot{\by}_{i,r}.
    \label{eq:ML-estimate-alpha-CAN}
\end{equation}
Substituting \eqref{eq:ML-estimate-alpha-CAN} into \eqref{eq:GLRT-CAN2}, the statistic takes the form of  $\ddot{\by}_{i,r}^{\rm H}\bm\Psi_r^{-1/2}\bm\Gamma_{i,r}\bm\Psi_r^{-1/2}\ddot{\by}_{i,r}$, where $\bm\Gamma_{i,r}=\bm\Psi_r^{-1/2}\ddot{\bD}_{i,r}
\big(\ddot{\bD}_{i,r}^{\rm H}\bm\Psi_r^{-1}\ddot{\bD}_{i,r}\big)^{-1} \ddot{\bD}_{i,r}^{\rm H}\bm\Psi_r^{-1/2}$ is the orthogonal projection onto the column space of the whitened target signature matrix ($\Psi_r^{-1/2}\ddot{\bD}_{i,r}$). Therefore, after whitening the
clutter-plus-noise, the GLRT statistic measures the energy of the observation lying in the target subspace. Let
$\Psi_r^{-1/2}\ddot{\bD}_{i,r}=\bU_{i,r}\bm\Sigma_{i,r}\bV_{i,r}^{\rm H}$ be the singular value decomposition of the whitened target signature, where $\bU_{i,r}\in\bbC^{N\times \rho_{i,r}}$ is semi-unitary and contains the left singular vectors associated with the $\rho_{i,r}=\mathrm{rank}(\Psi_r^{-1/2}\ddot{\bD}_{i,r})$ non-zero singular values. Then, the projection reduces to $\bU_{i,r}\bU_{i,r}^{\rm H}$, and the CAN detector becomes 
\begin{equation}
    {\rm T}_{i, \rm CAN} =  \max_{\Delta\bp, {\mathbf{v}}}\sum\nolimits_{r \in \calM_{\bp_i}^{\rm rx}} \norm{\bU_{i,r}^{\rm H}\bm{\Psi}_r^{-1/2}\ddot{\by}_{i,r}}^2 \test \delta_{i,\rm CAN}^{'} ,
    \label{eq:Final-GLRT-CAN}
\end{equation}
where $\delta_{i,\rm CAN}^{'} = \ln{\delta_{i,\rm CAN}}$. Here each rAP collects $N\gg|\calM^{\rm tx}|$ samples across antennas, subcarriers, and OFDM symbols. Hence, $\ddot{\bD}_{i,r}$ generally has full column rank and $\rho_{i,r}=|\calM^{\rm tx}|$. 
For a given candidate state $(\Delta\bp, \mathbf{v})$, the hypothesized target position and velocity uniquely determine the exact bistatic delay and Doppler shift for each tAP-rAP pair, which are then used to construct $\ddot{\mathbf{D}}_{i,r}(\Delta\mathbf{p}, \mathbf{v})$ evaluated in the GLRT. Because the resulting GLRT objective is highly non-convex and prone to local optima, exhaustive grid searches are computationally prohibitive. We therefore propose a PSO-aided optimization strategy to maximize the GLRT statistic, as detailed in Subsection~\ref{sec:5.3}.

Given the test \eqref{eq:Final-GLRT-CAN}, we can define the received sensing SCNR at the estimated target state $(\hat{\bp}, \hat{\mathbf{v}})$ that maximizes the test statistic, where $\hat{\bp} = \bp_i + \hat{\Delta \bp}$ is the estimated target position. Specifically, the sensing SCNR is defined as the ratio of target signal power in $\bU_{i,r}^{\rm H}\bm{\Psi}_r^{-1/2}\ddot{\by}_{i,r}$ to its total clutter-plus-noise power following whitening and subspace projection;
\begin{equation}
\begin{aligned}
\gamma_{i, \rm CAN}
&=\frac{\mathbb{E}\!\left[\sum_{r\in\mathcal{M}_{\bp_i}^{\rm rx}}\left\|\bU_{i,r}^{\rm H}\bm{\Psi}_r^{-1/2}
\ddot{\bD}_{i,r}\bm{\alpha}_{i,r}
\right\|^2\right]}{\mathbb{E}\!\left[
\sum\nolimits_{r\in\mathcal{M}_{\bp_i}^{\rm rx}}
\left\|\bU_{i,r}^{\rm H}\bm{\Psi}_r^{-1/2}
\left(\ddot{\bg}_r+\ddot{\bz}_r\right)\right\|^2\right]} \\
&=\frac{\displaystyle
\sum\nolimits_{r\in\mathcal{M}_{\bp_i}^{\rm rx}}
\operatorname{tr}\!\left(\bm{\Xi}_{i,r} \ddot{\bD}_{i,r}
\bC_{\bm{\alpha}_{i,r}} \ddot{\bD}_{i,r}^{\rm H}
\bm{\Xi}_{i,r}^{\rm H} \right)}{\displaystyle
\sum\nolimits_{r\in\mathcal{M}_{\bp_i}^{\rm rx}} \rho_{i,r}},
\end{aligned}
\label{eq:gamma_detection_single}
\end{equation}
where $\bC_{\bm{\alpha}_{i,r}}=\mathbb{E}[\bm{\alpha}_{i,r}\bm{\alpha}_{i,r}^{\rm H}]$ denotes the RCS covariance matrix defined in Section~\ref{sec:6}, and $\bm{\Xi}_{i,r}=\bU_{i,r}^{\rm H}\bm{\Psi}_r^{-1/2}$ for the notational compactness.

\subsection{Clutter As Unknown (CAU)} \label{sec:5.2}
In the CAU model, no prior statistical information about the clutter channel is assumed. Accordingly, from \eqref{eq:clutter}, $ \bar{\bg}_{r,m}(n)$ is treated as an unknown deterministic nuisance parameter. Following the same vectorization identity as in the previous subsection, we stack \eqref{eq:sensing-received-signal2} over the $N_s$ symbols as
\begin{equation}
\tilde{\by}_r(n)=\tilde{\bD}_{i,r}(n)\bm{\alpha}_{i,r}+\bS(n)\bg_r(n)+\tilde{\bz}_r(n),
\label{eq:y_CAU1}
\end{equation}
where $\bg_r(n)=\big[\varkappa^{\rm AP}_{r,m}\bar{\bg}_{r,m}^{\rm T}(n)\big]^{\rm T}_{m\in\calM^{\rm tx}}\in\bbC^{N_a^2|\calM^{\rm tx}|}$
collects the clutter channels of all tAPs, and
\begin{equation}
\bS(n)=\bX^{\rm T}(n)\otimes\bI_{N_a}\in\bbC^{N_aN_s\times N_a^2|\calM^{\rm tx}|},
\end{equation}
with $\bX(n)=[\bs(n,0),\dots,\bs(n,N_s-1)]\in\bbC^{N_a|\calM^{\rm tx}|\times N_s}$ and $\bs(n,n')=\big[\bs_m^{\rm T}(n,n')\big]^{\rm T}_{m\in\calM^{\rm tx}}\in\bbC^{N_a|\calM^{\rm tx}|}$ collecting the signals transmitted by all tAPs. Finally, stacking the observation signal over all $N_c$ subcarriers, the corresponding hypothesis test can be written as 
\begin{equation}
    \left\{\begin{array}{ll}
        H_1: & \ddot{\by}_{i,r} = \ds \ddot{\bD}_{i,r} \bm{\alpha}_{i,r} + \ddot{\bS} \ddot{\bg}_r + \ddot{\bz}_r \\
        H_0: & \ddot{\by}_{i,r} = \ds \ddot{\bS} \ddot{\bg}_r+\ddot{\bz}_r,
    \end{array} \right.
    \label{eq:hypothesis_CAU}
\end{equation}
where $\ddot{\by}_{i,r}=\big[\tilde{\by}_r^{\rm T}(0),\dots,\tilde{\by}_r^{\rm T}(N_c-1)\big]^{\rm T}\in\mathbb{C}^{N}$, and
$\ddot{\bD}_{i,r}\in\mathbb{C}^{N\times|\calM^{\rm tx}|}$,
$\ddot{\bg}_r\in\mathbb{C}^{N_cN_a^2|\calM^{\rm tx}|}$,
$\ddot{\bz}_r\in\mathbb{C}^{N}$ are defined similarly, and $\ddot{\bS}={\rm blkdiag}\big(\bS(0),\dots,\bS(N_c-1)\big)\in\mathbb{C}^{N\times N_cN_a^2|\calM^{\rm tx}|}$. In this model, $\bm\eta^{\rm CAU} = \{\Delta \bp, {\mathbf{v}}, \bm{\alpha}_{i,r}, \ddot{\bg}_r\}$ contains the unknown vectors over which we aim to solve the binary test in \eqref{eq:hypothesis_CAU}. We write the likelihood test as 
\begin{equation}
\frac{\underset{\Delta\bp,\mathbf v}{\max}\;
\prod_{r\in\calM^{\rm rx}_{\bp_i}}\underset{\bm\alpha_{i,r},\,\ddot{\bg}_r}{\max}
f\big(\ddot{\by}_{i,r}\,|\,\bm\eta^{\rm CAU}\big)}
{\prod_{r\in\calM^{\rm rx}_{\bp_i}}\underset{\ddot{\bg}_r}{\max}\,
f\big(\ddot{\by}_{i,r}\,|\,\ddot{\bg}_r\big)}
\test\delta_{i, \rm CAU},
    \label{eq:likelihood_unknownClutter}
\end{equation}
with $\delta_{i, \rm CAU}$ denotes the decision threshold. Since the only random term in \eqref{eq:hypothesis_CAU} is the noise, the PDF of the observation at rAP $r$ under ${H}_1$ is 
\begin{equation}
f(\ddot{\by}_{i,r}\,|\,\bm\eta^{\rm CAU}) = \frac{e^{-\sigma_z^{-2}\left\|\ddot{\by}_{i,r}-\ddot{\bD}_{i,r}\bm\alpha_{i,r}
-\ddot{\bS}\ddot{\bg}_r\right\|^2}}{(\pi\sigma_z^2)^N},
\label{eq:pdf_CAU}
\end{equation}
and under ${H}_0$ it follows by setting $\bm\alpha_{i,r}=\bm 0$. 
To maximize the likelihood under $H_0$, we minimize the exponent term with respect to $\ddot{\bg}_r$. The resulting clutter estimate is $\hat{\ddot{\bg}}_r=\ddot{\bS}^{\dagger}\ddot{\by}_{i,r}$, where $(\cdot)^\dagger$ denotes the Moore--Penrose pseudoinverse. Consequently, the residual energy is $\|\bm\Pi_{\ddot{\bS}}\ddot{\by}_{i,r}\|^2$, where
$\bm\Pi_{\ddot{\bS}}\triangleq\bI_N-\ddot{\bS}\ddot{\bS}^{\dagger}$ is the orthogonal projection onto the complement of the column space of $\ddot{\bS}$. In particular, if $\ddot{\bS}$ has full column rank, which requires $\bX(n)$ to be full-row rank on every subcarrier i.e $\text{rank}(\bX(n)) = \min(N_a|\calM^{\rm tx}|, N_s) = N_a|\calM^{\rm tx}|$, its pseudoinverse reduces to $\ddot{\bS}^{\dagger}=(\ddot{\bS}^{\rm H}\ddot{\bS})^{-1}\ddot{\bS}^{\rm H}$. In the derivation, we do not impose any specific assumption on the rank of the transmitted signal, keeping the derivation general. 
Under $H_1$, for a given $(\Delta\bp,\mathbf v)$, we minimize the projected residual energy with respect to $\bm{\alpha}_{i,r}$. Its solution is $\hat{\bm\alpha}_{i,r}=(\bm\Pi_{\ddot{\bS}}\ddot{\bD}_{i,r})^{\dagger}\bm\Pi_{\ddot{\bS}}\ddot{\by}_{i,r}$, which leaves the residual energy $\|\bm\Pi_{i,r}\ddot{\by}_{i,r}\|^2$, where
\begin{equation}
\bm\Pi_{i,r}=\bm\Pi_{\ddot{\bS}}-\bm\Pi_{\ddot{\bS}}\ddot{\bD}_{i,r}
\bF_{i,r}^{\dagger}\ddot{\bD}_{i,r}^{\rm H}\bm\Pi_{\ddot{\bS}},
\label{eq:Pi_target_CAU}
\end{equation}
with $\bF_{i,r}\triangleq\ddot{\bD}_{i,r}^{\rm H}\bm\Pi_{\ddot{\bS}}\ddot{\bD}_{i,r}$ and its rank can be defined as
\begin{equation}
\rho_{i,r}
\triangleq
\operatorname{rank}\left(\bm{\Pi}_{\ddot{\bS}} \ddot{\bD}_{i,r}\right)=
\operatorname{rank}(\bF_{i,r}),
\quad
0\leq\rho_{i,r}\leq |\calM^{\rm tx}|.
\label{eq:rho_CAU}
\end{equation}
In the full-rank case $\bF_{i,r}^{\dagger}=\bF_{i,r}^{-1}$. Taking the logarithm of \eqref{eq:likelihood_unknownClutter} and fusing the local statistics from all rAPs at the CPU gives
\begin{equation}
\max_{\Delta\bp,\mathbf v}
\sum\nolimits_{r\in\calM^{\rm rx}_{\bp_i}}
\left(
\|\bm\Pi_{\ddot{\bS}}\ddot{\by}_{i,r}\|^2
-
\|\bm\Pi_{i,r}\ddot{\by}_{i,r}\|^2
\right)
\underset{H_0}{\overset{H_1}{\gtrless}}
\delta_{i, \rm CAU}^{'},
\label{eq:GLRT_CAU1}
\end{equation}
where $\delta_{i, \rm CAU}^{'}=\sigma_z^2\ln\delta_{i, \rm CAU}$. By expanding the projection operations, the local energy difference can be expressed as
\begin{equation}
\begin{aligned}
&\|\bm\Pi_{\ddot{\bS}}\ddot{\by}_{i,r}\|^2
-\|\bm\Pi_{i,r}\ddot{\by}_{i,r}\|^2=\ddot{\by}_{i,r}^{\rm H}
\bm\Pi_{\ddot{\bS}}\ddot{\bD}_{i,r}
\bF_{i,r}^{\dagger}
\ddot{\bD}_{i,r}^{\rm H}
\bm\Pi_{\ddot{\bS}}\ddot{\by}_{i,r}.
\end{aligned}
\end{equation}
Furthermore, defining $\bU_{i,r}
\triangleq \ddot{\bD}_{i,r}
(\bF_{i,r}^{\dagger})^{1/2}$, the local energy difference then becomes
$\|\bU_{i,r}^{\rm H}
\bm\Pi_{\ddot{\bS}}\ddot{\by}_{i,r}\|^2$, and the CAU detector can be written as
\begin{equation}
{\rm T}_{i, \rm CAU}
=
\max_{\Delta\bp,\mathbf v}
\sum\nolimits_{r\in\calM^{\rm rx}_{\bp_i}}
\left\|
\bU_{i,r}^{\rm H}
\bm\Pi_{\ddot{\bS}}\ddot{\by}_{i,r}
\right\|^2
\underset{H_0}{\overset{H_1}{\gtrless}}
\delta_{i, \rm CAU}^{'}.
\label{eq:Final_GLRT_CAU}
\end{equation}
Note that the decision thresholds $\delta_{i,\rm CAN}'$ and $\delta_{i, \rm CAU}^{'}$ from \eqref{eq:Final-GLRT-CAN} and \eqref{eq:Final_GLRT_CAU} are set empirically to meet a required false-alarm probability, as detailed in Section~\ref{sec:6}.

Because in the CAU model, the detector utilizes the known transmitted waveform to identify the clutter subspace and project out the received signal onto its orthogonal complement through $\bm{\Pi}_{\ddot{\bS}}$, any target echo that lies in the clutter subspace will be removed as well. 
This imposes conditions on the transmitted signals 
and target signatures for the target to remain detectable 
after clutter cancellation.
These conditions are highlighted in \textit{Remark}~$1$ and \textit{Remark}~$2$.

\textit{Remark 1}: 
In the CAU model, on each subcarrier $n$, \eqref{eq:y_CAU1} provides $N_aN_s$ observations, while the clutter vector ${\bg}_r(n)$ contains $N_a^2|\calM^{\rm tx}|$ unknown coefficients. However, the dimension of the clutter subspace is determined by the rank of $\bS(n)$, which equals $N_a^2|\calM^{\rm tx}|$ for every subcarrier when it has full column rank. In particular, using the Kronecker-product rank identity \cite[(514)]{petersen2012matrix},
\begin{equation}
\operatorname{rank}(\bS(n))
=
\operatorname{rank}(\bX^{\rm T}(n))
\operatorname{rank}(\bI_{N_a})
=
N_a\operatorname{rank}(\bX(n)).
\label{eq:rank_S_CAU}
\end{equation}
Since cooperating tAPs transmit linear combinations of the same data and sensing streams, $\bX(n)$ is generally rank-deficient, with
$\operatorname{rank}(\bX(n))\le\min\big(N_a|\calM^{\rm tx}|,\,N_{\rm str},\,N_s\big)$, where $N_{\rm str}=K+\sum_{m \in {\mathcal{M}^{\rm tx}}} |{\cal S}_{m}|$ denotes the number of independent streams transmitted by the tAPs. Consequently, the dimension remaining after clutter projection over all subcarriers is
\begin{equation}
N-N_{\rm U}
=N_a\sum\nolimits_{n=0}^{N_c-1}\left(N_s-\operatorname{rank}(\bX(n))\right),
\label{eq:CAU_residual_dimension}
\end{equation}
where $N_{\rm U}=\operatorname{rank}(\ddot{\bS})
=N_a\sum_{n=0}^{N_c-1}\operatorname{rank}(\bX(n))\le N_a^2N_c|\calM^{\rm tx}|$ is the effective dimension of the stacked clutter subspace. 
Consequently, a nonzero clutter-free subspace remains 
available on subcarrier $n$ whenever 
$N_s > \mathrm{rank}(\mathbf{X}(n))$. However, the 
existence of such a subspace does not guarantee that 
the target echo survives clutter cancellation. For 
the target to be distinguishable from clutter, its 
projected echo must be nonzero at least at one of the 
receiving APs. A necessary condition is therefore
$\rho_{i,r} = \mathrm{rank}(
\boldsymbol{\Pi}_{\ddot{\mathbf{S}}}
\ddot{\mathbf{D}}_{i,r}) > 0$
for at least one 
$r \in \mathcal{M}_{\mathbf{p}_i}^{\mathrm{rx}}$.

\textit{Remark 2}: 
Consider a single bistatic path $m \rightarrow i \rightarrow r$ on subcarrier $n$. From
\eqref{eq:sensing_Channel} and \eqref{eq:sensing-received-signal2}, the received signal on the $n'$-th OFDM symbol under ${H}_1$ is
\begin{equation}
\begin{aligned}
    \bar{\mathbf{y}}_r(n,n') &= \left(\mathbf{H}_{i,r,m}(n,n')
+ \varkappa^{\rm AP}_{r,m}\bar{\mathbf{G}}_{r,m}(n)\right)\mathbf{s}_m(n,n') \\
&+ \bar{\mathbf{z}}_r(n,n'),
\end{aligned}
\label{eq:y_nnp}
\end{equation}
whereas under ${H}_0$ only the clutter term is present. The target channel varies across OFDM symbols only through the Doppler phase $\omega_{i,r,m}(n')$. If the target is hovering, i.e., $\mathbf{v}=\mathbf{0}$, then $f^d_{i,r,m}=0$ and $\omega_{i,r,m}(n')=1$ for all $n'$, so that $\mathbf{H}_{i,r,m}(n,n')=\tilde{\alpha}_{i,r,m}\mathbf{A}_{i,r,m}\xi_{i,r,m}(n)$ is constant over the observation interval, acting exactly like the clutter. The received signal then becomes
\begin{equation}
\bar{\mathbf{y}}_r(n,n') = \bar{\mathbf{G}}'_{r,m}(n)\,\mathbf{s}_m(n,n')
+ \bar{\mathbf{z}}_r(n,n'),
\end{equation}
with $\bar{\mathbf{G}}'_{r,m}(n)=\varkappa^{\rm AP}_{r,m}\bar{\mathbf{G}}_{r,m}(n)
+\mathbf{H}_{i,r,m}(n)$, which has the same form as the observation under ${H}_0$. Since the CAU model imposes no structural constraint on the unknown clutter matrix, the target contribution can be absorbed
into the nuisance clutter channel. Equivalently, the hovering target signature lies in the column space of the clutter matrix, so that $\bm\Pi_{\ddot{\bS}}\ddot{\bD}_{i,r}=\bzero$ and thus $\rho_{i,r}=0$. Therefore, the CAU projection completely removes the hovering target, regardless of its RCS. For a slowly moving target, $\omega_{i,r,m}(n')$ is the only feature that separates the target from the clutter. Hence, the retained target energy depends on the Doppler phase accumulated over the observation interval, $2\pi f^d_{i,r,m}N_sT_s$. This conclusion holds for every tAP--rAP link and subcarrier because the clutter model is independent per AP and per subcarrier.

The above detectability limitations are inherent to the CAU model and do not affect the CAN model, which exploits prior statistical information about the clutter channel.
As in the CAN model, we use the proposed PSO approach to estimate $(\Delta \bp,{\mathbf{v}})$. We then write the sensing SCNR given the GLRT in \eqref{eq:Final_GLRT_CAU}, evaluated at $(\hat{\bp}, \hat{\mathbf{v}})$,
\begin{equation}
\begin{aligned}
\gamma_{i, \rm CAU}
&=\frac{
\mathbb{E}\!\left[
\displaystyle\sum\nolimits_{r\in\mathcal{M}_{\bp_i}^{\rm rx}}
\left\|
\bU_{i,r}^{\rm H}
\bm{\Pi}_{\ddot{\bS}}
\ddot{\bD}_{i,r}
\bm{\alpha}_{i,r}
\right\|^2
\right]
}{
\mathbb{E}\!\left[
\displaystyle\sum\nolimits_{r\in\mathcal{M}_{\bp_i}^{\rm rx}}
\left\|
\bU_{i,r}^{\rm H}
\bm{\Pi}_{\ddot{\bS}}(\ddot{\bS} \ddot{\bg}_r+
\ddot{\bz}_r)
\right\|^2
\right]
} \\[1ex]
&=
\frac{
\displaystyle
\sum\nolimits_{r\in\mathcal{M}_{\bp_i}^{\rm rx}}
\operatorname{tr}\!\left(
\bU_{i,r}^{\rm H}
\bm{\Pi}_{\ddot{\bS}}
\ddot{\bD}_{i,r}
\bC_{\bm{\alpha}_{i,r}}
\ddot{\bD}_{i,r}^{\rm H}
\bm{\Pi}_{\ddot{\bS}}
\bU_{i,r}
\right)
}{
\displaystyle
\sigma_z^2
\sum\nolimits_{r\in\mathcal{M}_{\bp_i}^{\rm rx}}
\rho_{i,r}
},
\end{aligned}
\label{eq:Final_SCNR_CAU}
\end{equation}
where $\bC_{\bm\alpha_{i,r}}=
\mathbb{E}[\bm\alpha_{i,r}\bm\alpha_{i,r}^{\rm H}]$ and $\rho_{i,r}$ is defined in \eqref{eq:rho_CAU}.

\begin{algorithm}[t]
\caption{6D PSO-Based Estimator}
\label{alg:PSO}
\begin{algorithmic}[1]
\Require Search bounds $\{\bm {lb},\bm {ub}\}$, objective function ${\rm T}(\bx)$,
swarm size $N_{\rm p}$, maximum iterations $L_{\max}$,
$c_1,c_2,w_{\max},w_{\min}$, and stall threshold $L_{\rm s}$
\Ensure $\hat{\bx}$ and ${\rm T}(\hat{\bx})$

\State Initialize $\bx_p^{(0)}$ and $\mathbf{u}_p^{(0)}$ within the search bounds
for $p=1,\ldots,N_{\rm p}$
\State Evaluate ${\rm T}(\bx_p^{(0)})$ and initialize $\bp^{{\text{best}}}_p$ and $\bg^{{\text{best}}}$
\State Set the stall counter $l_{\rm stall}\leftarrow 0$

\For{$\ell=0,\ldots,L_{\max}-1$}
    \State $w_{\ell}=w_{\max}
    -\big (({w_{\max}-w_{\min}})/({L_{\max}-1})\big)\ell$
    \For{$p=1,\ldots,N_{\rm p}$}
        \State Generate
        $\br_{1,p}^{(\ell)},\br_{2,p}^{(\ell)}\sim\mathcal{U}(\mathbf{0},\mathbf{1})$
        \State Update $\mathbf{u}_p^{(\ell+1)}$ and $\bx_p^{(\ell+1)}$
        according to \eqref{eq:PSO_Update1}--\eqref{eq:PSO_Update2}, such that $\bm{lb} \le \bx_p^{(\ell+1)} \le \bm{ub}$
       
        \State Evaluate ${\rm T}(\bx_p^{(\ell+1)})$ and update $\bp^{{\text{best}}}_p$ and $\bg^{{\text{best}}}$
    \EndFor

    \If{the $\bg^{{\text{best}}}$ stagnates for $L_{\rm s}$ consecutive iterations}
        \State Reinitialize a fraction of the least-fit particles
        within  $\{\bm {lb},\bm {ub}\}$
    \EndIf

    \If{the stopping criterion is satisfied}
        \State \textbf{break}
    \EndIf
\EndFor

\State $\hat{\bx}\leftarrow \bg_{{\text{best}}}$
\Return $\hat{\bx}$ and ${\rm T}(\hat{\bx})$
\end{algorithmic}
\end{algorithm}

\subsection{PSO-based Estimator} \label{sec:5.3}
To solve \eqref{eq:Final-GLRT-CAN} and \eqref{eq:Final_GLRT_CAU}, we formulate a 6D PSO search algorithm, which is a population-based stochastic method that explores the global parameter space via cooperative candidate solutions (i.e., particles). Specifically, the state of the $p$-th particle at iteration $\ell$ represents a candidate 3D position offset ($\Delta\bp_p^{(\ell)}$) and velocity vector ($\mathbf{v}_p^{(\ell)}$),~defined~as
\begin{equation}
    \bx_p^{(\ell)}
    =\begin{bmatrix}
        \Delta\bp_p^{(\ell)}  &
        \mathbf{v}_p^{(\ell)} 
    \end{bmatrix}^{\rm T}
    \in \mathbb{R}^{6}.
    \label{eq:PSO_particle_position}
\end{equation}
To guarantee that candidate position offsets remain strictly inside the $i$-th radar cell, particle positions are clamped at each iteration within boundary vectors $\bm {lb} \le \bx_p^{(\ell)} \le \bm {ub}$, with $\bm {lb}$ and $\bm {ub}$ enforcing the radar cell dimensions as well as maximum velocity bounds. Then, each particle's fitness is evaluated directly by computing the GLRT objective function ${\rm T}_{i,\rm{CAN}}$ (${\rm T}_{i,\rm{CAU}}$) at the candidate state $\bx_p^{(\ell)}$. 
The personal best of the $p$-th particle is denoted by $\bp^{{\text{best}}}_p$, whereas $\bg^{{\text{best}}}$ denotes the best global solution identified by the entire swarm. The PSO update is then performed according to
\begin{equation}
    {\mathbf{u}}_p^{(\ell+1)} = w_{\ell}  {\mathbf{u}}_p^{(\ell)} + c_{1}\br_1^{(\ell)} \odot (\bp^{{\text{best}}}_p - \mathbf x_p^{(\ell)})+ c_{2}\br_2^{(\ell)} \odot (\bg^{{\text{best}}} - \mathbf x_p^{(\ell)}),
    \label{eq:PSO_Update1}
\end{equation}
\begin{equation}
    \mathbf x_p^{(\ell+1)} = \mathbf x_p^{(\ell)} + {\mathbf{u}}_p^{(\ell+1)}.
     \label{eq:PSO_Update2}
\end{equation}
Here, ${\mathbf{u}}_p^{(\ell)}$ denotes the velocity vector governing the step size and direction of particle $p$ at iteration $\ell$, $w_{\ell}$ is the adaptive inertia weight, and $c_1$ and $c_2$ are the so-called cognitive and social coefficients. Vectors $\br_1^{(\ell)}$ and $\br_2^{(\ell)}$ contain independent and identically distributed (i.i.d.) uniform random entries for each iteration. The cognitive and social terms guide each particle toward its personal and global optima. Interested readers are referred to \cite{shi1998modified} for further details. The PSO-aided detector operates as summarized in Algorithm~\ref{alg:PSO}.
\begin{table}[!t]
\centering
\caption{Simulation parameters (unless specified per Case Study)}
\label{tab:params}
\footnotesize
\renewcommand{\arraystretch}{1.15}
\begin{tabular}{@{}l l@{}}
\hline
\textbf{Parameter} & \textbf{Value} \\
\hline
Coverage area & $500\times500$~m$^2$ \\
max.\ number of APs $M$  & $40$  \\
AP height $|$ UE height & $10$~m $|$ $1.65$~m \\
Target altitude & $h_{\rm T}\sim\mathcal{U}[20,100]$~m \\
Number of UEs $K$ & $8$ \\
Antennas per AP $N_a$ & $4$ \\
Array geometry $|$ antenna spacing & ULA along $x$-axis $|$ $\lambda/2$ \\
Carrier frequency $f_c$ & $3$~GHz \\
Bandwidth $B$ $|$ subcarrier spacing $\Delta f$ & $20$~MHz $|$ $30$~kHz \\
Subcarriers $N_c$ $|$ active subcarriers $N_c^{\rm active}$ & $667$ $|$ $12$ \\
$T$ $|$ $T_{\rm CP}$ $|$ $T_s$ & $33.3$ $|$ $5$ $|$ $38.3$~$\mu$s \\
Coherence time $T_c$ $|$ $N_{\rm coher}$ & $50$~ms $|$ $1304$ \\
Sensing symbols $N_s$ & $14$ or $42$ \\
Training symbols $N_{tr}$ & $8$ (orthogonal pilots) \\
Transmit power $P_m$ $|$ pilot power $P_k$ & $2$~W $|$ $0.2$~W \\
Noise power spectral density $N_0$ & $-174$~dBm/Hz \\
Noise figure ${\rm NF}$ & $9$~dB \\
RCS variance $\sigma_\alpha^2$ & $10$~dBsm \\
Velocity distribution (per component) & $\mathcal{U}[-150,150]$~m/s \\
Radar cell size $c/(2B)$ & $7.5$~m \\
Target position distribution $(x,y)$ & $\mathcal{U}[0,500]$~m (per component) \\
Number of Monte Carlo realizations $N_{\rm MC}$ & $10^3$ (all case studies) \\ 
PSO particles $|$ max.\ iterations & $50$ $|$ $100$ \\
PSO parameters $c_1$ $|$ $c_2$ $|$ inertia $w$ & $1.5$ $|$ $1.5$ $|$ $[0.4,0.9]$ \\
PSO stall threshold $L_{\rm s}$ & $15$ \\
\hline
\end{tabular}
\end{table}
\begin{figure}[t]
    \centering
    \includegraphics{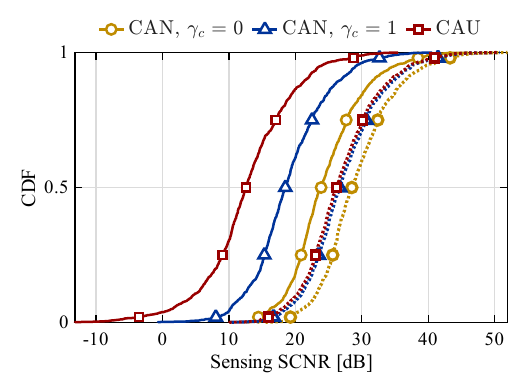}
    \caption{CDF of the sensing SCNR for clutter models with $N_s = 14$ (solid lines) and $N_s = 42$ (dotted lines).}
    \label{fig:sensing_scnr_cdf}
\end{figure}
\section{Numerical Simulations} \label{sec:6}
\begin{figure}[t]
    \centering
    \includegraphics{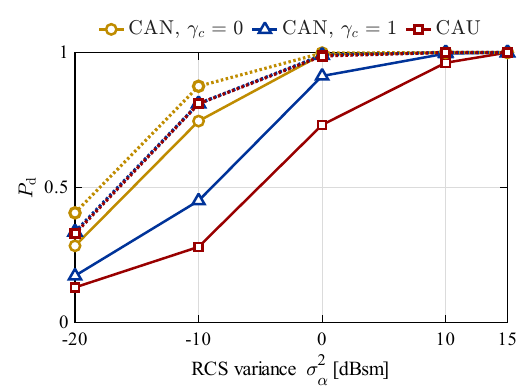}
    \caption{Detection probability $P_{\mathrm{d}}$ vs. $\sigma^2_{\alpha}$ comparing clutter models for $N_s = 14$ (solid lines) and $N_s = 42$ (dotted lines).}
    \label{fig:pd_vs_rcs}

    \vspace{6pt}

    \includegraphics{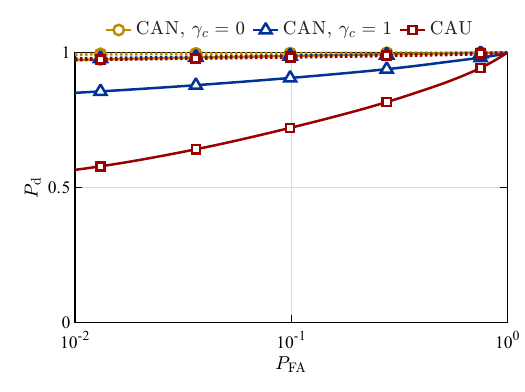}
    \caption{$P_{\mathrm{d}}$ vs.\ $P_{\mathrm{FA}}$ at $\sigma^2_{\alpha}=0$~dBsm comparing clutter models for $N_s = 14$ (solid lines) and $N_s = 42$ (dotted lines).}
    \label{fig:roc_rcs_0}
\end{figure}
We evaluate the proposed OFDM CF-ISAC framework using the simulation parameters in Table~\ref{tab:params}, unless specified otherwise per \textit{Case Study}. Under LSF association, each UE is served by $M_c=4$ APs at most. For sensing, we consider $S=4$ sensing zones and, depending on the case study, a scan cell can be served by $|\mathcal{M}_{\bp_i}^{\rm tx}|$ tAPs and $|\mathcal{M}_{\bp_i}^{\rm rx}|$ rAPs, as specified in each scenario. We vary $M$ and the tx/rx split across the case studies to assess their impact on C\&S performance.

The power budget $P_m$ in \eqref{eq:FPC} is defined per RE, and the noise variances are computed over the entire bandwidth, $\sigma_z^2=\sigma_k^2=N_0B\,{\rm NF}$, which is equivalent to transmitting $P_m/N_c$ per subcarrier with the noise variance computed over $\Delta f$. The target reflection coefficients are modeled as $\alpha_{i,r,m}\sim\mathcal{CN}(0,\sigma_\alpha^2)$, with $\sigma_\alpha^2$ specified in Table~\ref{tab:params}.

To keep the simulations tractable, only $N_c^{\rm active}=12$ uniformly spaced subcarriers, $n\in\{0,55,110,\dots,605\}$, are considered. This sub-sampling approximately preserves the delay-resolution properties of the full band. First, the Doppler phase evolves across OFDM symbols according to $f^d_{i,r,m}T_s$ and is thus unaffected by the subcarrier selection. Second, the considered subcarriers span $B_{\rm eff}=605\,\Delta f\approx 18.15$~MHz, giving a delay resolution $1/B_{\rm eff}\approx 55$~ns, close to the $1/B=50$~ns that determines the radar cell size $c/(2B)=7.5$~m. Third, their spacing of $55\,\Delta f\approx 1.65$~MHz yields an unambiguous delay of about $606$~ns and thus a bistatic path length of about $182$~m, far larger than the path-length variation within a radar cell; hence, no ambiguity arises within the search region. The specific indices determine the effective frequency span and ambiguity pattern. The chosen indices provide a good trade-off between delay resolution and ambiguity range, spanning most of $B$ while maintaining sufficiently large frequency separation. However, since fewer samples are coherently integrated, the absolute SCNR values are lower than those achievable with denser subcarriers, as we also showed in our previous work \cite{darabi2026joint}. Finally, each active subcarrier carries its own pilot, so that the channel is estimated directly on each of the $N_c^{\rm active}$ processed subcarriers.

Since $B\ll f_c$, the frequency dependence of the path loss across the band is negligible. Accordingly, in the simulations, the clutter covariance in~\eqref{eq:clutter} is modeled as spatially white and identical across subcarriers, $\bQ_{r,m}(n)=\mathbf I_{N_a^2}$, while independent clutter realizations are drawn on each subcarrier. Consequently, the clutter channel in~\eqref{eq:APchannel} has power $(\varkappa^{\rm AP}_{r,m})^2=\beta^{\rm AP}_{r,m}/(1+K^{\rm AP}_{r,m})$, where $\beta^{\rm AP}_{r,m}$ (including spatially correlated log-normal shadowing) and the LoS probability follow the 3D urban-micro model in~\cite[Tables 7.2-1, 7.2-2]{3gpp36873}, and the Rician factor $K^{\rm AP}_{r,m}$ is obtained from the LoS probability as in~\cite{dandrea2020uav}. The bistatic path gain follows the bistatic radar equation~\cite[Ch.~4]{willis2005bistatic}, $\beta_{i,r,m}=\lambda^2/\big((4\pi)^3 d_{i,m}^2 d_{i,r}^2\big)$, where the target RCS is absorbed into $\alpha_{i,r,m}$.

\begin{figure*}[t]
    \centering
    \includegraphics{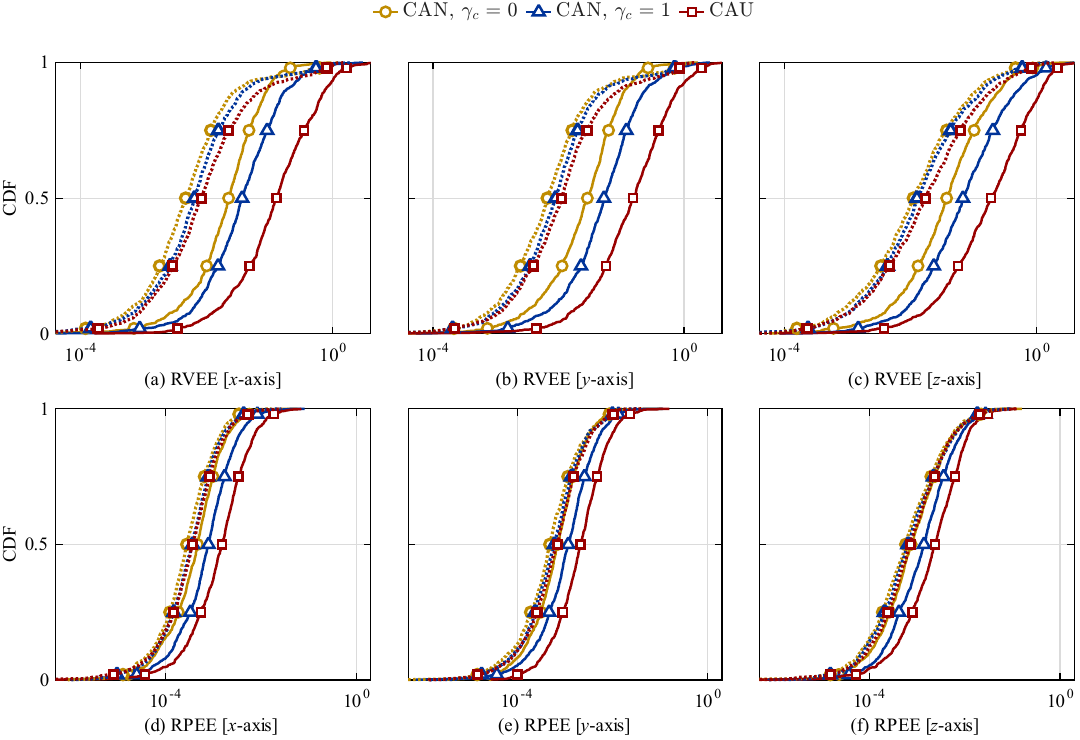}
    \caption{CDFs of the RVEE across (a) the $x$-axis, (b) the $y$-axis, and (c) the $z$-axis, and the RPEE across (d) the $x$-axis, (e) the $y$-axis, and (f) the $z$-axis, comparing different clutter models for $N_s = 14$ (solid lines) and $N_s = 42$ (dotted lines).}
    \label{fig:vel_pos_cdf}
\end{figure*}
Furthermore, the estimation accuracy in the following experiments is evaluated through the relative position and
velocity estimation errors (RPEE and RVEE), defined for each Cartesian component $j\in\{x,y,z\}$ as
\begin{equation}
    {\rm RPEE}_j=\frac{\big|[\hat{\Delta{\bp}}]_j-[\Delta\bp]_j\big|}
    {\|\bp_i+\Delta\bp\|},\qquad
    {\rm RVEE}_j=\frac{\big|[\hat{\mathbf{v}}]_j-[\mathbf{v}]_j\big|}{\|\mathbf{v}\|},
    \label{eq:relative_err}
\end{equation}
where $\hat{\Delta{\bp}}$ and $\hat{\mathbf{v}}$ are the corresponding PSO estimates. The errors are computed across all target-present realizations without conditioning on successful detection, and the PSO search is always performed within the radar cell containing the target.

\subsection{Case Study 1: CAN vs CAU}
In the first case study, we evaluate the sensing performance of both clutter models under a network configuration with $M=15$, $M_c=2$, $|\mathcal{M}_{\bp_i}^{\rm tx}| = 1$, $|\mathcal{M}_{\bp_i}^{\rm rx}| = 3$, and $S=4$ zones where a total of $3$ tAPs and $12$ rAPs exist in the service area. To establish a baseline, we introduce a clutter control scalar, $\gamma_c$, into the CAN model as $\bm{\Psi}_r= \gamma_c\ddot{\bQ}_r+\sigma_z^2\bI_N$. Here, $\gamma_c=1$ corresponds to the fully cluttered scenario, while $\gamma_c=0$ represents the ideal clutter-free case that serves as an upper bound for our analysis. 
Fig.~\ref{fig:sensing_scnr_cdf} shows the cumulative distribution function (CDF) of the sensing SCNR for the evaluated clutter models across two symbol lengths, $N_s \in \{14, 42\}$. As evident from the figure, when $N_s=14$ (solid lines), CAN outperforms CAU by exploiting prior knowledge through $\bm{\Psi}_r$. In contrast, CAU loses some desired-signal power due to clutter-subspace nulling. However, with a longer observation interval, $N_s=42$ (dotted lines), the performance gap between CAN and CAU vanishes, and both converge toward the clutter-free upper bound.

We also evaluate detection performance across clutter models. The detection thresholds are calibrated on the statistic returned by the complete 6D PSO search under the target-absent hypothesis. Specifically, the same PSO configuration (swarm size, number of iterations, stopping rule, and search bounds) is applied to $10^3$ realizations containing only clutter and noise. Separately for each detector and each value of $N_s$, the threshold $\delta_{i,\rm CAN}'$ ($\delta_{i,\rm CAU}'$) is set as the empirical $(1-P_{\rm FA})$-quantile of the resulting maximized statistics, with the false-alarm probability ($P_{\rm FA}$) referring to a single radar cell test. Fig.~\ref{fig:pd_vs_rcs} shows the detection probability $P_d$ versus target RCS for $P_{\rm FA}=0.1$, averaged over $10^3$ target-present realizations per clutter model, consistent with the sensing SCNR trends in Fig.~\ref{fig:sensing_scnr_cdf}. Finally, Fig.~\ref{fig:roc_rcs_0} plots $P_d$ versus $P_{\rm FA}$ for an RCS variance of $0$~dBsm and both values of $N_s$.

We then evaluate the target state estimation performance of the two models under the same configuration. Fig.~\ref{fig:vel_pos_cdf} presents the CDFs of the RVEE and the RPEE calculated in \eqref{eq:relative_err} across the evaluated clutter models. Consistent with the detection results, CAN outperforms CAU in parameter estimation, and increasing the observation interval (dotted lines in Fig.~\ref{fig:vel_pos_cdf}) improves estimation accuracy across all cases. Results indicate that for the fully cluttered CAN model (CAU), the RVEE remains below $4\%$ ($8\%$) in $90\%$ of cases for both $x$ and $y$ components, but increases to under $13\%$ ($19\%$) along the $z$-axis, reflecting the geometric resolution limits in the vertical direction, which will be discussed in subsequent subsections. Another reason is that, in this network configuration, each scan cell is served by only one tAP, and the system has only $3$ tAPs. Moreover, for both fully-cluttered CAN and CAU in the $90$th percentile, the RPEE remains well below $0.2 \%$, $0.3 \%$, and $0.5\%$ for $x$, $y$, and $z$. 
\begin{figure*}[t]
    \centering
    \includegraphics{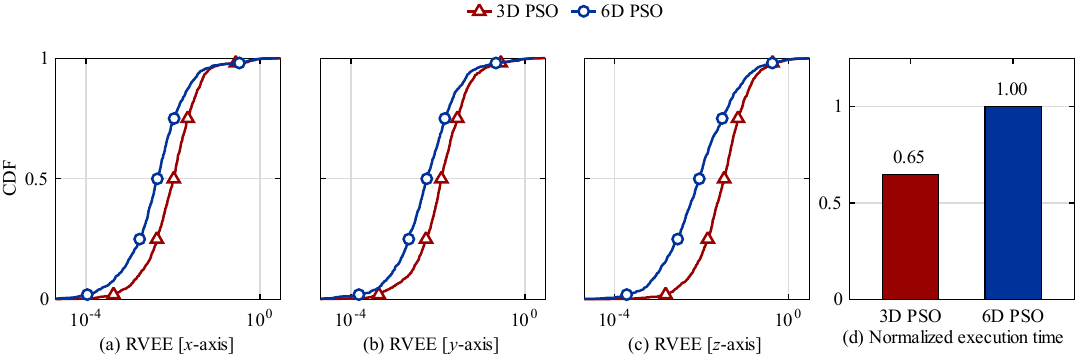}
    \caption{Comparison of 3D and 6D PSO: CDFs of the RVEE along (a) the $x$-axis, (b) the $y$-axis, and (c) the $z$-axis, and (d) normalized execution time.}
    \label{fig:cau_combined}
\end{figure*}

To conclude this case study, we compare the computational complexity of the two detectors. As seen from Section~\ref{sec:5}, both $\bm{\Psi}_r$ and $\ddot{\bS}$ are block-diagonal, so all matrix inversions are performed per
subcarrier. The CAN model retains all $N$ DoFs, which explains its superior performance for short observation intervals. This comes at the cost of inverting $N_c$ blocks of size $N_aN_s\times N_aN_s$ for each rAP, and of a per-candidate complexity of $\mathcal{O}(|\mathcal{M}^{\rm rx}_{\bp_i}|\,N N_aN_s|\mathcal{M}^{\rm tx}|)$. Conversely, in the CAU model, the clutter projection reduces the available DoFs to $N-N_{\rm U}$ in \eqref{eq:CAU_residual_dimension}, which is at least $N_cN_a(N_s-N_a|\mathcal M^{\rm tx}|)$. In return, the projection depends only on the transmitted signals and is therefore computed once for all rAPs. Moreover, since the GLRT statistic in \eqref{eq:Final_GLRT_CAU} only involves the $N-N_{\rm U}$ clutter-free dimensions, the per-candidate complexity drops to $\mathcal{O}(|\mathcal{M}^{\rm rx}_{\bp_i}|\,N_aN_s\,(N-N_{\rm U})\,|\mathcal{M}^{\rm tx}|)$, i.e., by a factor of $N/(N-N_{\rm U})$ w.r.t. the CAN. Hence, the same projection that causes CAU to lose parts of the target energy also reduces its computational load. In our simulations with $N_s=42$, CAU is about twice as fast as CAN while achieving the same estimation accuracy.
\begin{figure}[t]
  \centering
  \begin{tikzpicture}
    \node[anchor=south west, inner sep=0] at (0,0)
      {\includegraphics{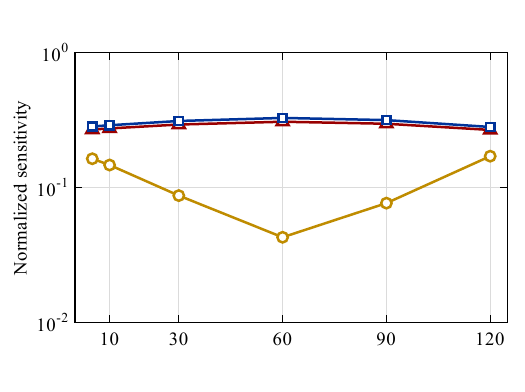}};
    \node[font=\small] at (1.94in, 2.40in)
      {\legentry{figred}{triangle*}~$\bar{\varsigma}_x$\quad
       \legentry{figblue}{square*}~$\bar{\varsigma}_y$\quad
       \legentry{figgold}{*}~$\bar{\varsigma}_z$};
    \node[font=\small] at (1.94in, 0.12in) {$h_{\mathrm{AP}}$ [m]};
  \end{tikzpicture}
  \caption{Normalized average Doppler sensitivity $\bar{\varsigma}$ vs. $h_{\rm AP}$.}
  \label{fig:doppler_sens}
\end{figure}     

\begin{figure*}[!t]
  \centering
  \includegraphics{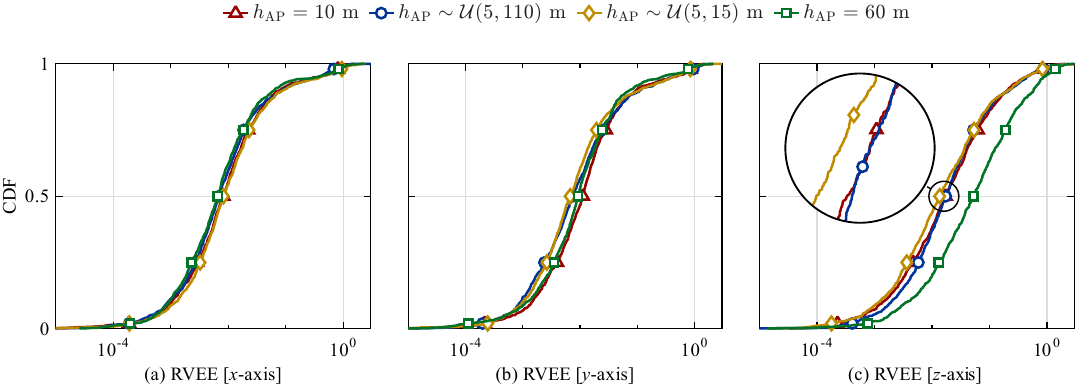}
  \caption{CDF of the RVEE for different AP heights: (a) $x$-, (b) $y$-, (c) $z$-axis.}
  \label{fig:hap_vel_zoom}
\end{figure*}
\subsection{Case Study 2: 3D vs. 6D PSO}
In this subsection, we compare the 3D and 6D PSO-based estimators under the CAU model, with $M=16$, $M_c=4$, $|\mathcal{M}^{\rm tx}_{\bp_i}| = 2$, $|\mathcal{M}^{\rm rx}_{\bp_i}| = 2$, $N_s = 42$, and $S=4$. In the 3D PSO, the position offset is not estimated, i.e., $\Delta\bp=\bzero$, and the target is assumed to be located at $\bp_i$, so that the search is restricted to the velocity vector $\mathbf v$, as in~\cite{darabi2026joint}.
Hence, the position accuracy of the 3D PSO is limited by the radar cell size, set by the range resolution $c/(2B)$, and the mismatch between $\bp_i$ and the true target position propagates to the velocity estimate through \eqref{eq:Doppler1}.
Fig.~\ref{fig:cau_combined}(a)--(d) shows the CDFs of the per-axis RVEE and the execution time normalized to that of the 6D PSO, respectively. By jointly estimating $(\Delta\bp, \mathbf v)$, the 6D PSO outperforms the 3D PSO on all axes. The largest gain is along the $z$-axis, where the 90th-percentile relative error decreases from $16\%$ to $9\%$. This gain comes at a moderate cost, as the execution
time of the 6D PSO is only about $1.5$ times that of the 3D PSO, and remains substantially lower than that of the exhaustive grid search
in~\cite{darabi2026joint}.

\subsection{Case Study 3: Geometry and Doppler Sensitivity}
In this subsection, we investigate how geometry affects velocity accuracy, in particular under the same network configuration as \textit{Case Study 1} with $N_s = 42$ fixed. To quantify this, following the velocity dilution of precision discussion in \cite{xiao2010observability}, we define the Doppler sensitivity of the $j$-th velocity component, with $j \in \{x,y,z\}$, directly from \eqref{eq:Doppler1} as 
\begin{equation}
    \varsigma_j = \sum\nolimits_{r \in \mathcal{M}^{\rm rx}_{\bp_i}} \sum\nolimits_{m \in \mathcal{M}^{\rm tx}}
    \left| {\partial f^d_{i,r,m}}/{\partial v_j} \right|^2.
    \label{eq:sensitivity}
\end{equation}
To facilitate interpretation and bound the sensitivity metric within $[0,1]$, we utilize the normalized Doppler sensitivity $\bar{\varsigma}_j = \frac{\lambda^2}{4N_{\rm b}}\,\varsigma_j$ such that 
\begin{equation}
  \bar{\varsigma}_j 
= \frac{1}{N_{\rm b}} \sum\nolimits_{r \in \mathcal{M}^{\rm rx}_{\bp_i}} \sum\nolimits_{m \in \mathcal{M}^{\rm tx}}
\left( \frac{[{\mathbf u}_{i,m}]_j + [{\mathbf u}_{i,r}]_j}{2} \right)^2,  
    \label{eq:sensitivity_normalized}
\end{equation}
here $[{\mathbf u}_{i,m}]_j$ ($[{\mathbf u}_{i,r}]_j$) is the $j$-th component of the transmit (receive) unit vector from \eqref{eq:Doppler1} and $N_{\rm b}$ is the number of bistatic links. Accordingly, \eqref{eq:sensitivity_normalized} provides a direct geometric measure of how strongly the $j$-th velocity component affects the observed Doppler shifts; a small value of $\bar{\varsigma}_j$ indicates that changes in the $j$-th velocity component produce only weak Doppler variations across the considered bistatic links, thereby degrading its estimation accuracy.
Extracting \eqref{eq:sensitivity} directly from \eqref{eq:Doppler1} for the $z$ component we obtain 
\begin{equation}
    \frac{\partial f^d_{i,r,m}}{\partial v_z}
    = - \frac{1}{\lambda}\left( \frac{h_{\rm T}-h_m}{d_{i,m}} + \frac{h_{\rm T}-h_r}{d_{i,r}} \right),
    \label{eq:dfdvz}
\end{equation}
here $h_{\rm T}$, $h_m$, and $h_r$ denote the heights of the target, tAP $m$, and rAP $r$, respectively. From \eqref{eq:dfdvz}, it can be seen that $\bar{\varsigma}_z$ grows with the height difference between the target and the APs and decreases with AP--target distance, leading to three observations. Firstly, because the horizontal AP--target distances are typically much larger than the height differences, $\bar{\varsigma}_z \ll \bar{\varsigma}_x, \bar{\varsigma}_y$, making the vertical component harder to estimate. Secondly, if the target flies at the same altitude as the APs, the vertical Doppler sensitivity can decrease significantly. Lastly, when the tAP is below the target and the rAP is above it (or vice versa), vertical motion lengthens one leg of the bistatic path and shortens the other, so their contributions in \eqref{eq:dfdvz} partially cancel.

Fig.~\ref{fig:doppler_sens} shows the average sensitivities versus the AP height $h_{\rm AP}$ for targets with $h_{\rm T} \sim \mathcal{U}[20,100]$~m and the same horizontal AP positions. While $\bar{\varsigma}_x$ and $\bar{\varsigma}_y$ are almost unaffected, $\bar{\varsigma}_z$ reaches its minimum when $h_{\rm AP}$ lies within the target altitude range and increases as the APs move below or above it. This is consistent with Fig.~\ref{fig:hap_vel_zoom}(a)--(c), where the $v_z$ estimation error is the largest for $h_{\rm AP} = 60$~m, whereas the $x$ and $y$ components remain unchanged. These results also indicate that vertical velocity accuracy depends not only on the average AP height but also on the distribution of AP heights. In particular, introducing moderate height diversity around $h_{\rm AP} = 10$~m, as in $h_{AP} \sim \mathcal{U}[5,15]$~m, yields the best vertical estimation accuracy among the considered configurations. In contrast, a wider height distribution, $h_{AP} \sim \mathcal{U}[5,110]$~m, achieves performance comparable to the fixed-height configuration at $h_{\rm AP} = 10$~m. Therefore, increasing AP height alone does not guarantee improved vertical accuracy; what matters is the relative height difference between the APs and the targets relative to their AP–target distances. This suggests that selecting a favorable combination of AP heights, rather than simply increasing AP altitude or maximizing height spread, is the key to improving vertical velocity estimation.
\begin{figure*}[t]
    \centering
    \includegraphics{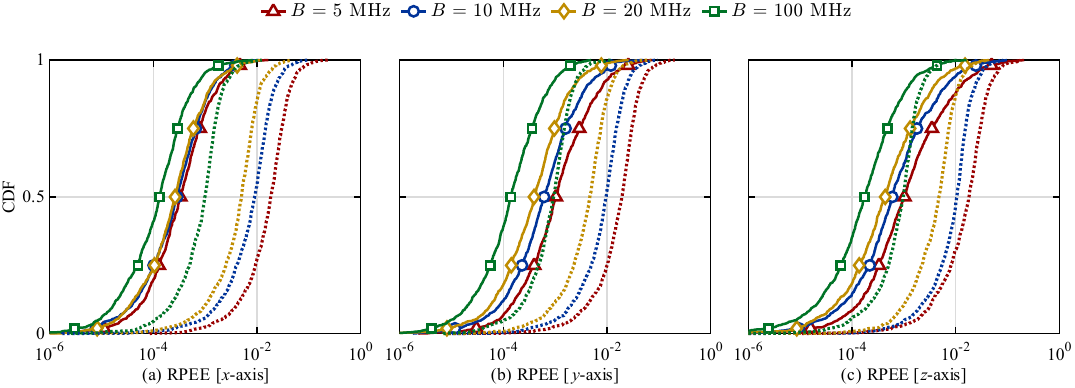}
    \caption{CDFs of the RPEE along each axis: (a) $x$, (b) $y$, and (c) $z$ for different $B$, with (solid lines) and without (dotted lines) PSO refinement.}
    \label{fig:bw_pos_cdf}
\end{figure*}

\begin{figure}[t]
    \centering
    \includegraphics{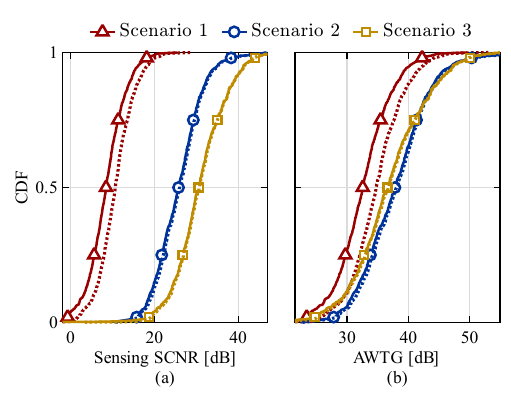}
    \caption{CDF of (a) the sensing SCNR and (b) the AWTE for different deployment scenarios under CAU (solid lines) and CAN (dotted lines).}
    \label{fig:ap_scenarios_scnr}
\end{figure}
\begin{figure*}[t]
    \centering
    \includegraphics{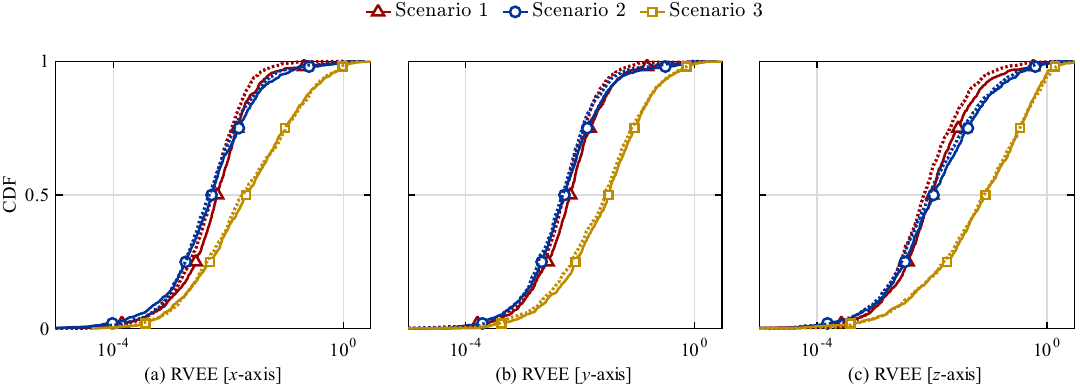}
    \caption{CDFs of the RVEE along the (a) $x$-, (b) $y$-, and (c) $z$-axes for different deployment scenarios under the CAU (solid lines) and CAN (dotted lines) models.}
    \label{fig:ap_scenarios_rvee}
\end{figure*}

\subsection{Case Study 4: Bandwidth and range resolution}
In this subsection, we examine the role of the occupied bandwidth $B$ in position estimation, with $M=16$, $M_c=4$, $|\mathcal{M}_{\bp_i}^{\rm tx}| = 2$, and $|\mathcal{M}_{\bp_i}^{\rm rx}| = 2$, $N_s=42$ and $S = 4$, with a total of $8$ tAPs and $8$ rAPs in the network. We vary $B \in \{5, 10, 20, 100\}$~MHz while keeping $\Delta f = 30$~kHz and $N_c^{\rm active} = 12$ fixed. The total radiated power $P_m$ is kept constant, so that the noise power $N_0B\,{\rm NF}$ grows with $B$ and the SNR per processed subcarrier decreases as $1/B$. Accordingly, the total number of subcarriers $N_c=\lfloor B/\Delta f\rceil$ grows with $B$, and the same number of active tones, with indices $n=0,\Delta n,\ldots,11\Delta n$ where $\Delta n=\lfloor N_c/N_c^{\rm active}\rfloor\in\{13,27,55,277\}$ corresponds to each $B$ in this experiment, is spread over a wider portion of the band. We then define the effective occupied bandwidth as the frequency separation between the first and last active tones, i.e., $B_{\rm eff}=11\Delta n\Delta f \in \{4.29,8.91,18.15,91.4\}$~MHz. Since the PSO search is confined to the inspected radar cell, i.e., $|\Delta p_j|\le c/(4B)$ for $j \in \{x,y,z\}$ and $\Delta \bp = [\Delta p_x,\Delta p_y,\Delta p_z]$, and the subcarrier spacing $\Delta n\Delta f$ keeps the unambiguous bistatic path length (at least $\frac{c}{\Delta n\Delta f}\approx36$~m for $B=100$~MHz) well above the cell size; no range ambiguity arises within the search region.

Fig.~\ref{fig:bw_pos_cdf} shows the CDF of the RPEE per axis. Increasing $B$ improves the position estimation in two ways. First, it reduces the radar cell size $c/(2B)$, so that the initial position uncertainty, and hence the
PSO search region, becomes smaller. Second, since the active subcarriers span a wider band $B_{\rm eff}$, the delay resolution becomes finer, and the GLRT objective varies more sharply with the position offset $\Delta\bp$, allowing the PSO to locate the target more precisely within the cell. As a result, the error decreases on all three axes; in particular, the 90th-percentile RPEE along the $z$-axis drops by about one order of magnitude, from $1.2\times10^{-2}$ at $B=5$~MHz to $1.2\times10^{-3}$ at $B=100$~MHz. Notably, these gains are obtained even though the SNR per processed subcarrier decreases with $B$, confirming that the improvement stems from the smaller
radar cell and the wider band. The dotted lines show the case without PSO refinement, i.e., $\Delta\bp=\bzero$ and $\hat{\bp}=\bp_i$, whose error is limited by the cell size. For all bandwidths, the PSO estimate (solid lines) achieves a considerably lower error, confirming that the refinement improves the position accuracy beyond the resolution set by the radar cell.

\begin{figure}[t]
    \centering
    \includegraphics{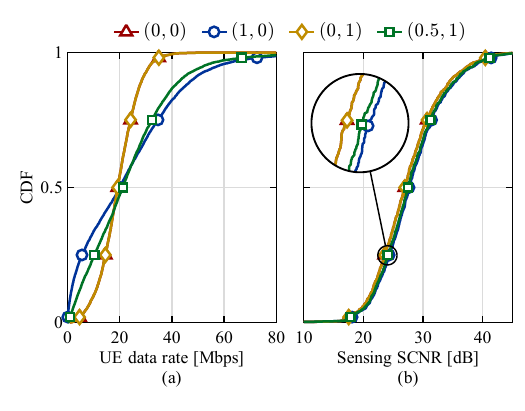}
    \caption{CDFs of (a) the UE data rate and (b) the sensing SCNR for different $(\kappa_c, \kappa_s)$.}
    \label{fig:10}
\end{figure}

\subsection{Case Study 5: AP vs. Antenna Density}
In this case study, we investigate whether a fixed antenna budget is better allocated to many single-antenna APs or fewer multi-antenna APs. Fixing the total antenna count at $M N_a = 40$ and total transmit power at $16$~W, we evaluate three configurations with an $80\%/20\%$ tAP/rAP split:
\begin{itemize}
    \item \textbf{Scenario~1 (Distributed):} $M=40$ single-antenna APs ($N_a=1$, $32$~tAPs, $8$~rAPs, $P_m=0.5$~W).
    \item \textbf{Scenario~2 (Hybrid):} $M=10$ multi-antenna APs ($N_a=4$, $8$~tAPs, $2$~rAPs, $P_m=2$~W).
    \item \textbf{Scenario~3 (Concentrated):} $M=5$ multi-antenna APs ($N_a=8$, $4$~tAPs, $1$~rAP, $P_m=4$~W).
\end{itemize}
In all three scenarios, $N_s=42$, each UE is served by $M_c=4$ tAPs, and we consider a single sensing zone ($S=1$). We report results for both the CAU (solid lines) and CAN (dotted lines) models, thereby separating the effect of the CAU projection from that of antenna concentration. Fig.~\ref{fig:ap_scenarios_scnr}(a) shows that the sensing SCNR improves as antennas are concentrated into fewer APs, with Scenario~3 achieving the highest SCNR and Scenario~1 the lowest, for both models. However, the SCNR in~\eqref{eq:gamma_detection_single} and~\eqref{eq:Final_SCNR_CAU} is normalized by the dimension of the target subspace,
$\sum_{r}\rho_{i,r}$, which equals the number of bistatic links ($256$, $16$, and $4$ in Scenarios~1--3, respectively). To isolate this effect, Fig.~\ref{fig:ap_scenarios_scnr}(b) plots the aggregate whitened target energy (AWTE), defined as the numerator of~\eqref{eq:gamma_detection_single} for CAN,  and as the numerator of ~\eqref{eq:Final_SCNR_CAU} divided by $\sigma_z^2$ for CAU. Once the normalization is removed, the median gap between Scenarios~3 and~1 decreases from $22.1$~dB to $4$~dB for CAU and from $20$~dB to $2$~dB for CAN, and Scenario~2 collects the highest target energy under both models. Thus, the large SCNR advantage of concentrated deployments stems primarily from the rank normalization rather than stronger beamforming gains. Still, aggregate energy alone does not fully predict detection performance, as the test statistics have different DoFs.

The gap between CAN and CAU also depends on the deployment. Following \textit{Remark~1} and also verified numerically, $\operatorname{rank}(\bX(n))$ equals $32$, $16$, and $12$ in Scenarios~1--3, respectively. In Scenario~1, every single-antenna tAP transmits its own sensing stream, so that the rank is limited by $N_a|\calM^{\rm tx}|$, whereas in Scenarios~2 and~3 it is limited by the number of independent streams ($N_{\rm str}$). Consequently, the CAU projection retains $23.8\%$, $61.9\%$, and $71.4\%$ of the observation dimensions in Scenarios~1--3, respectively, and the target-energy loss is largest in Scenario~1. Accordingly, a gap of about $2.20$~dB in median between CAN and CAU remains in Scenario~1, whereas the two models nearly coincide in Scenarios~2 and~3. This shows that, even with $N_s=42$, for which CAU and CAN perform similarly in \textit{Case Study~1}, the loss introduced by CAU depends not only on the number of OFDM symbols, but also on the rank of the transmitted signal matrix and the resulting dimensions left after clutter nulling.

However, Fig.~\ref{fig:ap_scenarios_rvee} shows the opposite trend for 3D velocity estimation: Scenario~1 achieves the lowest RVEE, Scenario~2 attains comparable accuracy, whereas Scenario~3 fails to recover the 3D velocity accurately. This holds for both clutter models, with CAN (dotted lines) providing only a slight improvement over CAU (solid lines), mainly in Scenario~1. This is because concentrating antennas at an AP does not increase the number of distinct bistatic Doppler observations. Conversely, distributing antennas across more APs creates more bistatic links with diverse spatial viewpoints, improving 3D velocity observability. Remarkably, Scenario~1 achieves the best velocity accuracy despite retaining the fewest observation dimensions after clutter projection, confirming that its advantage stems from the geometric diversity of the bistatic links. Overall, these results demonstrate that a higher sensing SCNR does not guarantee accurate velocity estimation, highlighting the spatial macro-diversity of CF architectures as a key enabler for 3D velocity sensing in future ISAC networks.

\subsection{Case Study 6: ISAC performance}
In this case study, we investigate the trade-offs between C\&S under the network configuration with $M=16$, $M_c=4$, $|\mathcal{M}_{\bp_i}^{\rm tx}| = 2$, $|\mathcal{M}_{\bp_i}^{\rm rx}| = 2$, $N_s = 42$, and $S=4$ with total $8$ tAPs and $8$ rAPs in the network. Firstly, we investigate the impact of the GFPA on C\&S through different values of $\kappa_c$ and $\kappa_s$. Fig.~\ref{fig:10} shows the achievable data rate and the CAU sensing SCNR CDFs for different combinations of $\kappa_c$ and $\kappa_s$. In particular, from Fig.~\ref{fig:10}~(a), compared with uniform allocation ($\kappa_c =\kappa_s = 0 $), $\kappa_c > 0$ shifts each tAP's communication power toward the UEs with the strongest channels, which improves the rates of the best UEs at the expense of the weakest ones. In this configuration, as unique tAPs are allocated to inspect each radar cell, the normalization $s_m$ in~\eqref{eq:FPC} yields $s_m(\beta^{\rm tx}_{i,m})^{\kappa_s}=1$ for any $\kappa_s$, so that, as evident from the figure, the power split between C\&S is unchanged. In contrast, the sensing SCNR is only mildly affected by $(\kappa_c,\kappa_s)$. Among the considered configurations, $(\kappa_c,\kappa_s)=(0.5,1)$ provides better balance between C\&S.

\begin{figure*}[t]
    \centering
    \includegraphics{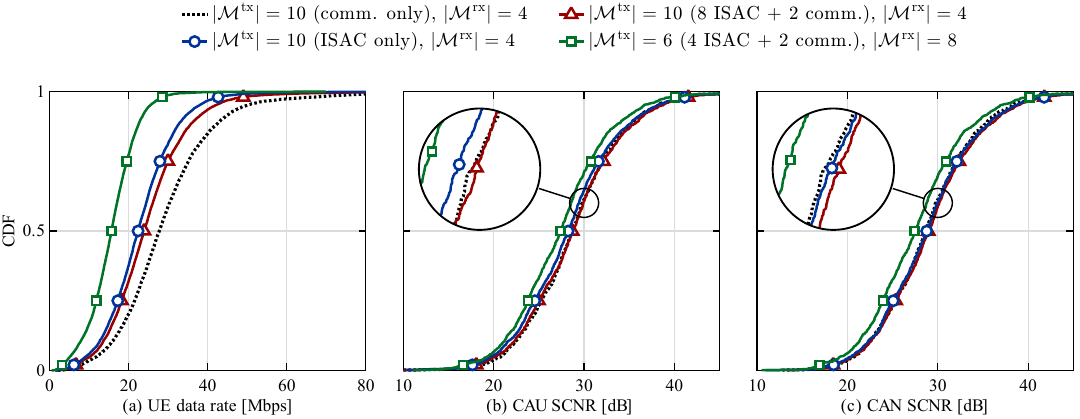}
    \caption{CDFs of (a) the UE data rate and the sensing SCNR under (b) the CAU and (c) the CAN models for different tAP/rAP allocations.}
    \label{fig:12}
\end{figure*}

Secondly, we investigate different transceiver allocations, with $M=14$ and at most $|\mathcal{M}^{\rm tx}| = 10$ tAPs, and $|\mathcal{M}^{\rm rx}| = 4$ rAPs, $N_s=42$, and $S=4$ zones, by varying the split among communication-only (comm.) tAPs, ISAC tAPs, and rAPs (Fig.~\ref{fig:12}). Allocating all tAPs to communication (dotted line) yields the highest data rate and, at the same time, a high sensing SCNR under both clutter models, showing that the DL data signals alone already illuminate the target effectively. Increasing the number of ISAC tAPs slightly reduces the data rate, as part of the power budget is devoted to sensing and the sensing beams interfere with the UEs, while the sensing SCNR remains almost unchanged. Interestingly, when all tAPs perform ISAC, CAN slightly outperforms the no-ISAC case, whereas CAU performs slightly worse. This follows from \textit{Remark}~$1$: $\operatorname{rank}(\bX(n))$ is set by the number of independent transmitted streams, and each sensing stream, carrying its own
symbols, can enlarge the clutter subspace nulled by CAU. Hence, the additional illumination from the sensing beams is offset by greater target-energy loss in the projection. By contrast, the CAN model benefits only from the illumination gain. Finally, reducing the number of tAPs in favor of dedicated rAPs degrades both metrics, especially data rate, because of lower aggregate transmit power.

\section{Conclusions} \label{sec:7}

This paper has investigated joint target detection and 
3D position--velocity estimation in an OFDM-based 
CF-mMIMO ISAC network under two clutter models, CAN 
and CAU. For the latter, we have shown that clutter 
cancellation depends on the rank of the transmitted 
signal matrix and the Doppler phase accumulated over 
the observation interval. Under the assumed clutter 
model, stationary targets cannot be distinguished from 
clutter, whereas longer observation intervals can 
substantially reduce the performance gap between CAN 
and CAU for moving targets.

Joint position--velocity estimation improves velocity 
estimation accuracy at a moderate increase in 
computational cost. In the considered scenario, the 
6D estimator reduces the 90th-percentile relative 
vertical velocity error from 16\% to 9\%. Furthermore, 
under fixed antenna and transmit power budgets, 
geographically distributed antennas provide better 
velocity estimation accuracy despite lower sensing 
SCNR, highlighting the importance of bistatic geometry 
over array gain alone.

The numerical results also show that communication 
signals alone can provide effective target illumination. 
Dedicated sensing streams may even degrade CAU 
performance by enlarging the clutter subspace and 
increasing the target energy lost through projection.

Future work will address multi-target scenarios and 
the robustness of the proposed framework to 
synchronization errors, inter-carrier interference, 
and imperfect knowledge of clutter statistics.

\section*{Acknowledgment}

The authors used ChatGPT (OpenAI) to assist in 
revising and improving the presentation of the 
Abstract, Introduction, and Conclusions. 
The authors reviewed the resulting text and take 
full responsibility for the content of the article.

\balance
\bibliographystyle{IEEEtran}
\bibliography{references}
\end{document}